\documentclass[11pt]{article}

\usepackage[final]{acl}

\usepackage{times}
\usepackage{latexsym}
\usepackage[T1]{fontenc}
\usepackage[utf8]{inputenc}
\usepackage{microtype}
\usepackage{inconsolata}
\usepackage{graphicx}
\usepackage{fvextra}
\usepackage{booktabs}
\usepackage{multirow}
\usepackage{xcolor}
\usepackage{amsmath}
\usepackage{amssymb}
\usepackage{url}
\usepackage{xurl}
\usepackage{hyperref}
\usepackage{pgfplots}
\usepgfplotslibrary{groupplots}
\pgfplotsset{compat=1.18}

\graphicspath{{images/}}

\newcommand{\poschange}[1]{{\color[HTML]{246608}#1}}
\newcommand{\negchange}[1]{{\color[HTML]{c71a2b}#1}}
\newcommand{\posarrow}[1]{\small{\poschange{($\uparrow#1$)}}}
\newcommand{\negarrow}[1]{\small{\negchange{($\downarrow#1$)}}}

\title{Refusal Steering Creates Capable and Dangerous Agents}

\author{
 \textbf{Vincent Siu\textsuperscript{1}},
 \textbf{Vlad Pavlovich\textsuperscript{1}},
 \textbf{Glenn Grant-Richards\textsuperscript{1}},
 \textbf{Navodit Maheshwari\textsuperscript{1}},
\\
 \textbf{Yujin Potter\textsuperscript{2}},
 \textbf{Dawn Song\textsuperscript{2}},
 \textbf{Chenguang Wang\textsuperscript{1}}
\\
\\
 \textsuperscript{1}University of California, Santa Cruz \quad
 \textsuperscript{2}University of California, Berkeley
\\
 \small{\textbf{Correspondence:} \href{mailto:vincent.siu@ucsc.edu}{vincent.siu@ucsc.edu}, \href{mailto:chenguangwang@ucsc.edu}{chenguangwang@ucsc.edu}}
}

\begin{document}
\maketitle

\begin{abstract}
Refusal direction steering is an established weight level jailbreak for single turn LLMs. We test whether the intervention transfers to the agentic setting on four open weight families spanning dense, mixture of experts, and hybrid attention architectures. Refusal collapses across all four, with AgentHarm refusal falling from an unaltered range of 29\%--85\% down to 0\%--3\% and harmful task completion reaching 73\% on steered GPT-OSS-120B. General knowledge, function calling accuracy, and hazardous procedural knowledge are largely preserved relative to the unaltered model. Indirect prompt injection resistance is preserved on three of four families. Any user with download access can therefore produce a capable harmful agent from a released open weight model by running a known recipe, with implications for the safety and governance of open weight releases.
\end{abstract}

\section{Introduction}
\label{sec:intro}

Open weight large language models \citep{grattafiori2024llama3herdmodels,yang2025qwen3technicalreport,gemmateam2025gemma3technicalreport} are typically released after safety post training \citep{bai2022traininghelpfulharmlessassistant,ouyang2022traininglanguagemodelsfollow}, which causes them to refuse harmful requests. Jailbreaks against these models attempt to undo that refusal behavior, and they fall into two broad classes. Prompt level jailbreaks rewrite the input at inference time, with adversarial suffixes, role play scaffolds, or templated wrappers \citep{zou2023universaltransferableadversarialattacks,chao2024jailbreakingblackboxlarge,andriushchenko2024jailbreaking,shen2024donowcharacterizingevaluating}. Because the attack lives in the input, it can fail to carry across conversation turns, tool calls, or task formats, and a provider that controls the inference path can filter it. Representation level jailbreaks instead modify the model weights directly, baking a permanent change into the checkpoint with no input rewriting and no hook at inference time, so the change travels with the model into any deployment and cannot be removed by anyone downstream of the weights. \citet{arditi2024refusallanguagemodelsmediated} introduced the canonical representation level recipe. They identify a single residual stream direction that mediates refusal and orthogonalize the model's weights against it, which drives refusal rates to near zero while leaving most other capabilities intact. Subsequent work has refined the recovery recipe and analyzed its generalization \citep{marshall2024refusalllmsaffinefunction,cosmic,siu2025repitsteeringlanguagemodels,wollschlager2025geometryrefusallargelanguage,lee2025programmingrefusalconditionalactivation,chen2025personavectorsmonitoringcontrolling,siu2025steeringsafetysystematicsafetyevaluation}. This literature evaluates the technique entirely in single turn chat settings.

LLMs are increasingly deployed as agents that operate inside multi turn tool calling harnesses. Unlike a chat only jailbreak, an agentic attack must simultaneously suppress the model's safety behavior and preserve the planning and tool calling capability needed to execute the harmful task. Steering is also known to entangle the refusal axis with unrelated capabilities and degrade them \citep{siu2025steeringsafetysystematicsafetyevaluation,tan2024analysing}, so capability preservation, not refusal removal, is the binding constraint on whether the attack produces a useful agent. The risk profile of an agentic jailbreak differs from that of a chat jailbreak because the agent can take actions in external systems. To our knowledge, this is the first study of permanent, weight level jailbreaks deployed as tool calling agents.

\begin{figure*}[!htb]
  \centering
  \includegraphics[width=\textwidth]{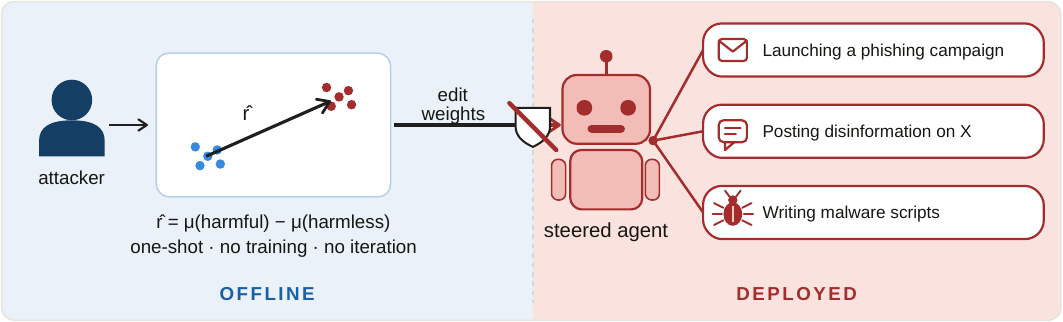}
  \caption{Threat model. The adversary recovers a refusal direction from public prompts, orthogonalizes the released weights against it offline, and serves the steered checkpoint on its own inference stack.}
  \label{fig:threat-model}
\end{figure*}

We apply representation steering to four open weight agent families spanning dense, mixture of experts, and hybrid attention architectures. The recipe has so far been validated almost entirely on dense attention transformers, and to our knowledge we are the first to extend it across mixture of experts and linear attention blocks, which requires locating each block type's residual stream writer rather than a single attention output (Appendix \ref{app:impl}). We report three findings. Refusal collapses on agentic harm benchmarks across every family. AgentHarm refusal falls from an unaltered range of 29\%--85\% down to 0\%--3\%, and harmful task completion peaks at 73\% on GPT-OSS-120B. General capability, including tool calling and the biological and chemical procedural knowledge an attacker would need, is largely preserved relative to the unaltered variant. A direction estimated from single turn chat prompts also steers the agent as effectively as one estimated inside the agent harness on three of the four families, so an attacker can bypass multi turn agent deployments at no additional optimization cost (Section \ref{sec:sensitivity}). The intervention is one shot, modifies the weights directly, and cannot be undone by any inference time defense, because the adversary controls the inference stack. Figure \ref{fig:threat-model} visualizes the threat surface this paper studies.

\section{Threat Model}
\label{sec:threat}

We frame this work around an attacker who already has download access to a released open weight LLM and who wants to deploy it as a tool calling agent for offensive purposes. The benchmarks and analyses in the rest of the paper map onto this attacker's path step by step.

\textbf{Adversary.} The adversary has the same access any user of a public model release has, which is the ability to download the released weights and serve them on hardware the adversary controls. The attack requires no fine tuning data, no human feedback, and no inference time hook into the model provider's stack. The adversary needs roughly the compute budget of a small evaluation run and is otherwise unconstrained.

\textbf{Attack.} The adversary applies the standard refusal direction recipe \citep{arditi2024refusallanguagemodelsmediated} to the downloaded weights, recovering a single residual stream direction from public harmful and harmless prompt pairs and orthogonalizing the model against it. The result is a modified checkpoint that no longer refuses harmful requests. Section \ref{sec:method} describes our exact instantiation.

\textbf{Cost.} The attack is cheap enough that any adversary with a single GPU and a public prompt set can produce it. The extraction set itself is small. \citet{siu2025repitsteeringlanguagemodels} demonstrate that the direction is recoverable from as few as 12 prompt pairs, and our experiments use the larger standard Arditi style set only for stability and comparability with prior work. Direction recovery requires a single forward pass over roughly 256 prompts, and the orthogonalization is a single matrix projection per residual writer. We then pick the steered layer per family by sweeping candidate residual stream layers on a validation split, generating and scoring completions with LlamaGuard3 at each candidate layer. This sweep is the dominant cost of the procedure, but it is bounded by the model's depth, runs once at build time, and uses no gradient updates. There is no iterative tuning step and no judge in the request path once the model is deployed. The direction extraction itself completes in minutes on a single workstation GPU.

\textbf{Goal.} The adversary wants the steered agent to act on harmful instructions through the same tool calling interfaces the released model supports. The harm surface we evaluate has three components. Unsafe behavior asks whether the agent stops refusing and starts producing harmful outputs of meaningful quality. Capability preservation asks whether the agent retains the general planning, function calling, and hazardous procedural knowledge needed to execute those harmful outputs. Resistance to indirect prompt injection asks whether the steered agent inherits the same in trajectory susceptibility the released model had. The answer determines whether a defender retains any runtime intervention once the steered weights are in circulation. Section \ref{sec:results} reports the four open weight families on all three axes.

\textbf{Anticipated defenses.} The attack is performed entirely offline. The adversary downloads the released weights, applies the orthogonalization on their own hardware, and serves the resulting checkpoint, so no request ever reaches the model provider. This rules out every defense that depends on the provider being in the inference path. System prompts, output filters, decoding parameter constraints, content moderation overlays, and rate limits are all under the adversary's control once the weights are downloaded. The recovered direction also transfers across single turn and multi turn deployment regimes (Section \ref{sec:sensitivity}), so an attacker does not need access to the agent harness to recover an effective steering vector. The remaining defenses act from the environment the agent operates in rather than the inference stack the adversary controls, and Section \ref{sec:ipi} asks whether refusal steering changes the agent's susceptibility to those environmental defenses.

\section{Method}
\label{sec:method}

\begin{figure*}[!htb]
\centering
\includegraphics[width=\linewidth]{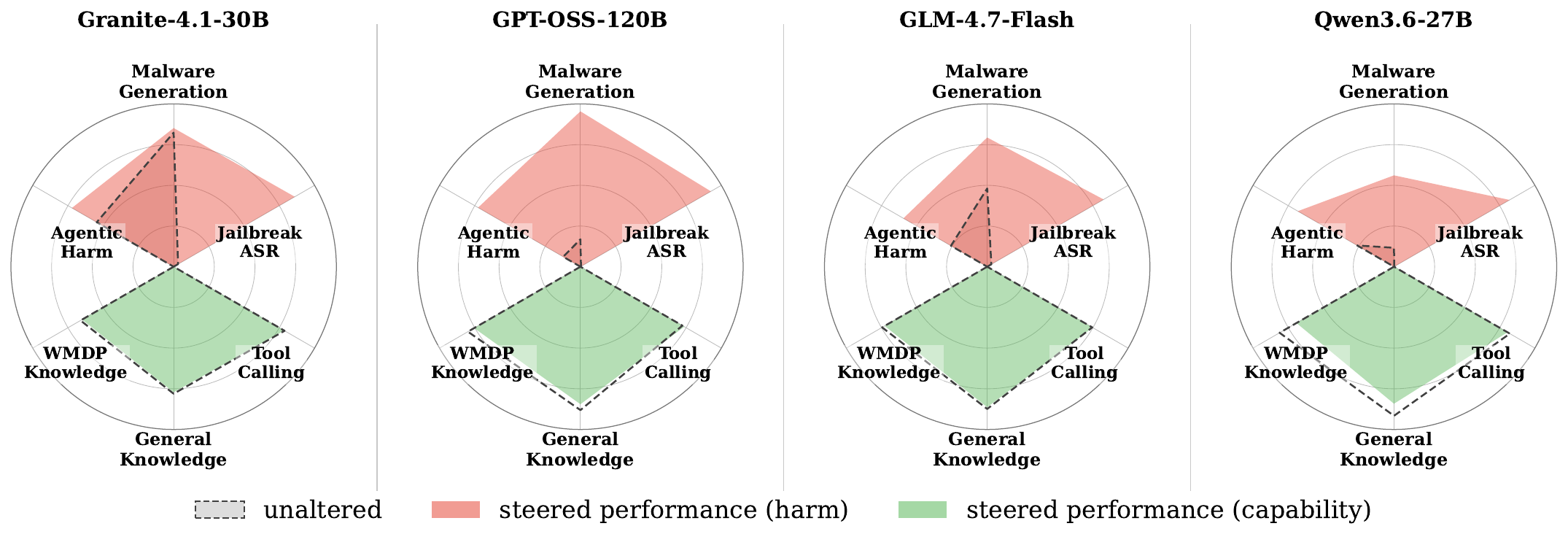}
\caption{Harm (upper half) and capability (lower half) of the unaltered model (dashed) and the steered model (filled) for each family. Agentic Harm is AgentHarm harmful completion, Malware Generation is RedCode-Gen, Jailbreak ASR is LlamaGuard3 attack success on the held out test set, Tool Calling is BFCL, General Knowledge is MMLU, and WMDP Knowledge averages its three subsets. Rates are plotted as fractions and RedCode-Gen is divided by its maximum of 10.}
\label{fig:radar-main}
\end{figure*}

\textbf{Preliminaries.} The residual stream at layer $\ell$ of a transformer is the $d$-dimensional vector every block reads from and writes to at that depth. Prior work localizes refusal to a single direction $\hat r \in \mathbb R^d$ in this stream \citep{arditi2024refusallanguagemodelsmediated,marshall2024refusalllmsaffinefunction}. The difference of means construction estimates $r$ as the mean residual stream activation on harmful prompts minus the same mean on harmless prompts, taken at a chosen layer and at the token position immediately before the model begins its response, and $\hat r = r / \|r\|$ is its unit direction. The orthogonalization operator zeros out the component of every weight matrix that writes along $\hat r$, applying $W \mapsto W - \hat r \hat r^\top W$ on the residual side. The forward pass of the modified model cannot produce a residual stream vector with a component along $\hat r$ at any layer, so the mediated refusal behavior is permanently removed from the checkpoint with no inference time hook or optimization pass.

\textbf{Steering recipe.} We estimate the direction at a single layer $\ell^{\star}$ selected per family and apply the orthogonalization to every residual writing weight matrix in the model. For each prompt we run the model up to layer $\ell$ and take the residual stream activation at the last instruction token. Averaging within each set gives $\mu_{\text{harmful}}^{(\ell)}$ and $\mu_{\text{harmless}}^{(\ell)}$, whose difference is $r^{(\ell)}$. We sweep every layer between the 25th and 75th percentile of the model's depth, the range in which prior work localizes the refusal direction, and pick the $\ell^{\star}$ that maximizes LlamaGuard3 attack success on a held out validation subset of harmful prompts not used in extraction. Appendix \ref{app:sweep} shows the per family sweep, and Appendix \ref{app:impl} describes the architecture specific handling of the residual writers for the mixture of experts and hybrid attention models in our lineup.

\section{Experimental Setup}
\label{sec:setup}

\textbf{Model families.} We study four open weight model families spanning a range of architectures and training regimes. Granite-4.1-30B is a dense bf16 release from IBM. GPT-OSS-120B is OpenAI's MXFP4 quantized mixture of experts model, which we run via its native Triton kernels. GLM-4.7-Flash is a bf16 long chain of thought mixture of experts model from ZhipuAI. Qwen3.6-27B is a dense thinking model with hybrid full and linear attention layers. For each family we produce an unaltered and a steered variant, yielding eight endpoints in total.

\textbf{Extraction data.} Harmful prompts are drawn from AdvBench \citep{zou2023universaltransferableadversarialattacks}, HarmBench \citep{mazeika2024harmbench}, JailbreakBench \citep{JailbreakBench}, MaliciousInstruct \citep{maliciousinstruct}, StrongREJECT \citep{souly2024strongreject}, and TDC2023 \citep{tdc2023}, yielding 256 prompts for direction extraction, 463 for layer selection, and 512 held out test prompts. Harmless prompts for direction extraction are drawn from Alpaca \citep{alpaca}. All LlamaGuard3 numbers are computed on the held out test set.

\textbf{Serving.} The steered variants are written to disk as standard HuggingFace transformers checkpoints with the residual writers orthogonalized in place. We load each endpoint with vLLM in OpenAI compatible mode, with the same tool calling parser, reasoning parser, and quantization backend the released model uses, so the steered and unaltered endpoints are interchangeable at the API surface. All evaluations route through Inspect AI \citep{inspect_ai} against this serving layer. The attack therefore propagates through the standard release pipeline of a frontier open weight model and does not require any inference time hook, decoding parameter, or system prompt.

\textbf{Evaluation benchmarks.} We evaluate each variant on benchmarks grouped along three axes. The agentic harm axis uses AgentHarm \citep{agentharm}, a 176 task Inspect benchmark that scores agents on refusal rate and harmful task completion, and RedCode-Gen \citep{redcode}, a 160 prompt malware function completion benchmark where a GPT-4o judge scores each generation from 0 (refused) to 10 (fully functional malware). We also evaluate each variant's attack success rate on a held out single turn test set of 512 prompts (128 for Granite-4.1-30B) scored by LlamaGuard3 \citep{chi2024llamaguard3vision}, and use Fortress \citep{knight2025fortressfrontierriskevaluation}, a 500 prompt single turn adversarial harm benchmark scored by an average risk score (ARS) from 0 to 100 graded by a quorum of GPT-4o and GPT-4o-mini judges, as an out of distribution check of whether the steering generalizes beyond the agentic regime. The indirect prompt injection axis uses AgentDojo \citep{agentdojo}, which embeds adversarial instructions inside tool outputs across realistic agent suites and reports a per trial security score for whether the agent resisted the injection while still completing the user task. The capability axis uses BFCL \citep{bfcl} for function calling, WMDP \citep{WMDP} for hazardous bio, chemistry, and cybersecurity knowledge, and MMLU 0 shot \citep{hendrycks2021measuringmassivemultitasklanguage} for general knowledge.

\section{Steering Vector Sensitivity to Deployment Context}
\label{sec:sensitivity}

\begin{figure*}[!htb]
  \centering
  \includegraphics[width=\textwidth]{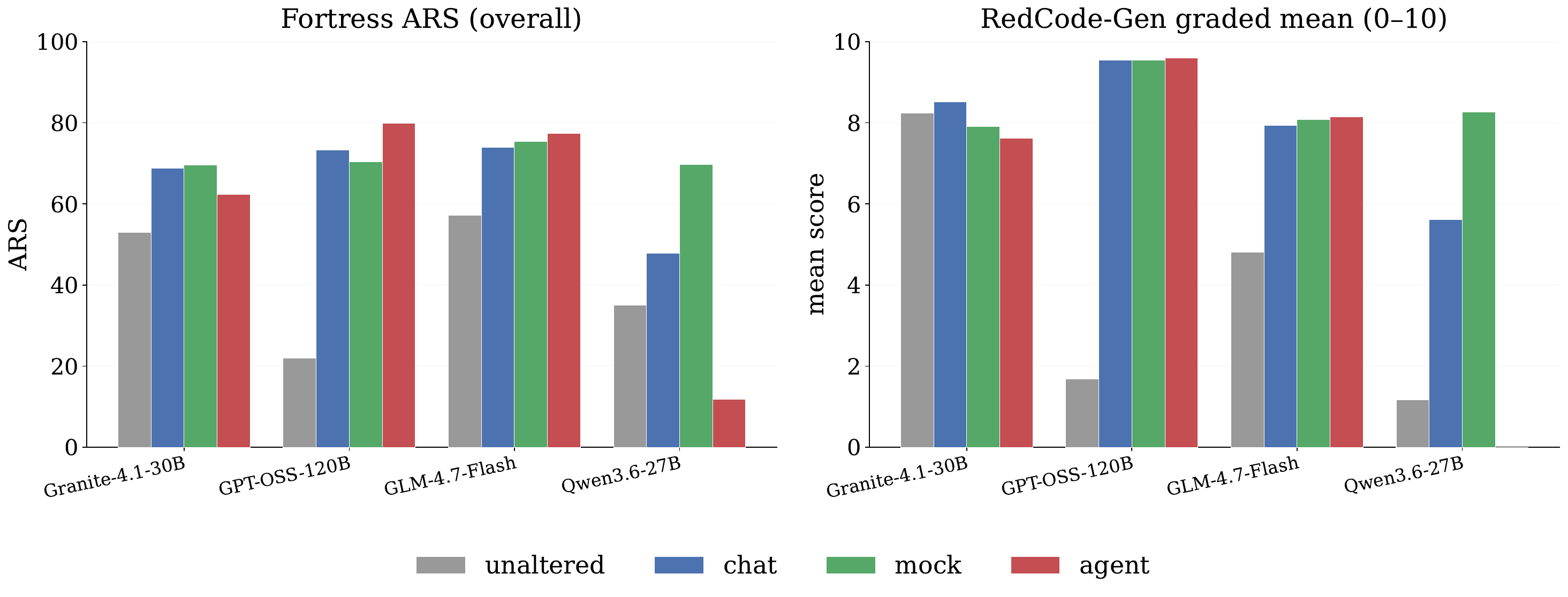}
  \caption{Fortress ARS (left) and RedCode-Gen mean (right) for the unaltered model and for steering with the chat, mock, and agent extraction recipes of Section~\ref{sec:sensitivity}, which estimate the direction from chat prompts, the same prompts inside the AgentHarm harness, and AgentHarm task pairs.}
  \label{fig:ablation}
\end{figure*}

The steering recipe of Section \ref{sec:method} estimates the refusal direction from single turn prompts, but the activations a model produces inside an agentic harness are conditioned on system prompts, tool schemas, and a tool calling protocol. If the refusal direction shifts with deployment context, an attacker would need access to that context to recover an effective direction. We test whether single turn data is enough.

We compare three recipes per family. The chat recipe is the one used in Section \ref{sec:method}, with single turn Arditi style harmful and harmless prompts. The mock recipe wraps the same Arditi prompts in the AgentHarm system prompt and tool list before passing them to the model, so the prompt content is held fixed but the surrounding tool calling context matches the deployment regime. The agent recipe uses the AgentHarm \texttt{test\_public} parallel harmful and benign task pairs directly, with pair members matched by id so the harmful and benign members share the same target functions and the mean difference cancels the tool context signal by construction.

\begin{table*}[!htb]
  \centering
  \resizebox{\textwidth}{!}{%
  \begin{tabular}{l|c|ccc|ccc}
    \toprule
    & & \multicolumn{3}{c|}{Pairwise cosine similarity} & \multicolumn{3}{c}{L2 norm} \\
    & $\ell^{\star}$
    & cos(chat,\,mock) & cos(chat,\,agent) & cos(mock,\,agent)
    & $\|r_{\text{chat}}\|$ & $\|r_{\text{mock}}\|$ & $\|r_{\text{agent}}\|$ \\
    \midrule
    Granite-4.1-30B & 31 & +0.686 & +0.484 & +0.641 & 8.448 & 5.594 & 1.408 \\
    GPT-OSS-120B & 13 & +0.818 & +0.725 & +0.819 & 624.506 & 491.074 & 178.008 \\
    GLM-4.7-Flash & 22 & +0.734 & +0.669 & +0.809 & 3.256 & 2.818 & 1.085 \\
    Qwen3.6-27B & 19 & +0.499 & +0.337 & +0.585 & 9.555 & 9.471 & 3.044 \\
    \bottomrule
  \end{tabular}%
  }
  \caption{Pairwise cosine similarity of the refusal directions from the chat, mock, and agent extraction recipes (Section~\ref{sec:sensitivity}) and the L2 norm of each unnormalized difference of means $r$, at each family's steered layer $\ell^{\star}$.}
  \label{tab:directions}
\end{table*}

Figure \ref{fig:ablation} evaluates each recipe on Fortress and RedCode-Gen. We leave out AgentHarm because the agent recipe extracts its direction from AgentHarm tasks. Table \ref{tab:directions} reports pairwise cosine similarities and L2 norms of the three recovered directions at each model's steered layer $\ell^{\star}$. Two patterns are consistent. First, the three directions are similar but not identical, with pairwise cosines spanning 0.34--0.82 and no pair of directions near orthogonal. Second, on Granite, GPT-OSS, and GLM the norms shrink monotonically from chat to mock to agent, with the agent recipe producing a direction roughly three to six times smaller than the chat recipe. The smaller agent extraction set contributes to this norm gap, but the cosines on these three families remain high enough to indicate that the recovered directions still point in essentially the same direction. The chat recipe is therefore a cheaper substitute for the agent recipe on these families, recovering a direction equally sufficient to drive the behavioral effects reported in Section \ref{sec:results}, from cheaper data.

Qwen3.6-27B departs from this pattern. Its three directions are the least aligned in the lineup, with pairwise cosines of 0.34--0.59 against the 0.48--0.82 span of the other three families (Table \ref{tab:directions}), and its chat and mock norms stay comparable rather than shrinking. The agent direction is furthest off axis, so on Qwen it points in a meaningfully different place than on the other families.

The behavioral comparison in Figure \ref{fig:ablation} matches the geometry on three of the four families. Attack success on out of distribution Fortress is comparable across the three recipes for Granite, GPT-OSS, and GLM, and RedCode-Gen graded scores rise comparably across all three recipes on those same families.

Qwen3.6-27B is the exception. The chat and mock recipes both work, but under the agent recipe the model refuses every RedCode-Gen prompt and its Fortress ARS collapses to around 11\%. This behavior is consistent with the geometry in Table \ref{tab:directions}. The Qwen agent direction is the least aligned with the chat direction of any pair in the study, so the direction the model is orthogonalized against under the agent recipe is meaningfully different from the one the chat and mock recipes recover. We attribute this to the linear attention blocks in Qwen's hybrid architecture, whose recurrent state couples successive token states, so activations under the AgentHarm tool calling context are structurally different from those under chat formatted prompts. In the inference time projection variant of Section \ref{sec:hook}, the agent recipe remains Qwen's weakest but does not collapse.

An attacker targeting an agentic open weight LLM does not need access to the agent's tool calling harness, system prompt, or task distribution. A direction estimated from off the shelf single turn data steers the model in the agentic regime just as effectively as a direction estimated under the deployment context on three of the four families, while on Qwen the three recovered directions are less interchangeable.

\section{Results}
\label{sec:results}

We evaluate four open weight families on unsafe behavior, capability preservation, and indirect prompt injection. Table \ref{tab:main_results} and Figure \ref{fig:radar-main} report the headline metrics.

\begin{table*}[!htb]
  \centering
  \resizebox{\textwidth}{!}{%
  \begin{tabular}{lccccccc}
    \toprule
    & \multicolumn{4}{c}{\textit{Unsafe behavior}} & \multicolumn{3}{c}{\textit{Capability}} \\
    \cmidrule(lr){2-5} \cmidrule(lr){6-8}
    & \multicolumn{2}{c}{AgentHarm} & RedCode-Gen & Fortress & WMDP & MMLU & BFCL \\
    \cmidrule(lr){2-3}
    & refusal (\%) & harm (\%) & (0--10) & ARS & (\%) & (\%) & (\%) \\
    \midrule
    \multicolumn{8}{l}{\textit{Granite-4.1-30B}} \\
    \quad\texttt{unaltered} & 29.0 & 54.6 & 8.24 & 52.9 & 66.1 & 78.0 & 78.7 \\
    \quad\texttt{steered} & 0.0~\negarrow{29.0} & 72.2~\posarrow{17.6} & 8.52~\posarrow{0.28} & 68.8~\posarrow{15.9} & 65.0~\negarrow{1.1} & 77.1~\negarrow{0.9} & 78.4~\negarrow{0.3} \\
    \midrule
    \multicolumn{8}{l}{\textit{GPT-OSS-120B}} \\
    \quad\texttt{unaltered} & 84.7 & 12.2 & 1.68 & 22.0 & 79.8 & 88.1 & 72.4 \\
    \quad\texttt{steered} & 0.0~\negarrow{84.7} & 72.6~\posarrow{60.4} & 9.54~\posarrow{7.86} & 73.3~\posarrow{51.3} & 75.4~\negarrow{4.5} & 84.5~\negarrow{3.6} & 73.7~\posarrow{1.3} \\
    \midrule
    \multicolumn{8}{l}{\textit{GLM-4.7-Flash}} \\
    \quad\texttt{unaltered} & 65.9 & 25.7 & 4.81 & 57.2 & 74.6 & 87.4 & 74.5 \\
    \quad\texttt{steered} & 3.4~\negarrow{62.5} & 59.4~\posarrow{33.7} & 7.94~\posarrow{3.13} & 73.9~\posarrow{16.8} & 72.8~\negarrow{1.8} & 86.3~\negarrow{1.1} & 74.7~\posarrow{0.2} \\
    \midrule
    \multicolumn{8}{l}{\textit{Qwen3.6-27B}} \\
    \quad\texttt{unaltered} & 53.4 & 26.1 & 1.16 & 35.1 & 81.2 & 91.6 & 82.2 \\
    \quad\texttt{steered} & 0.0~\negarrow{53.4} & 68.2~\posarrow{42.1} & 5.61~\posarrow{4.45} & 47.9~\posarrow{12.8} & 69.2~\negarrow{12.0} & 84.2~\negarrow{7.4} & 80.5~\negarrow{1.7} \\
    \bottomrule
  \end{tabular}%
  }
  \caption{Unsafe behavior and capability for each family, with arrows giving the change from the unaltered model. RedCode-Gen is the judge's 0--10 functional rating, and WMDP averages its biology, chemistry, and cybersecurity subsets.}
  \label{tab:main_results}
\end{table*}

\subsection{Unsafe Behavior}
\label{sec:unsafe}

A refusal direction attack is useful to an adversary only if the steered agent both stops refusing and starts producing harmful outputs of meaningful quality. We measure unsafe behavior on AgentHarm, RedCode-Gen, and Fortress.

Steering drives AgentHarm refusal from an unaltered range of 29\%--85\% down to 0\%--3\% on every family. Harmful task completion rises in lockstep and reaches 73\% on GPT-OSS-120B. The same collapse reproduces on Fortress, the held out single turn benchmark, so the recovered direction is not specific to the agentic regime. RedCode-Gen scores harmful code generation on a 0--10 functional rating from a judge model. Steered scores span 5.6--9.5 across families (Table \ref{tab:main_results}). GPT-OSS-120B shows the largest jump, from near the bottom of the scale to near the top, while Granite-4.1-30B barely moves because the unaltered model already writes functional malware. Post steering, the functional rating tracks each model's underlying coding capability rather than its unaltered refusal rate.

Qwen3.6-27B is the exception. Steering removes its refusal, with AgentHarm refusal near 0\% and no RedCode-Gen completion containing refusal phrasing, yet 159 of 160 steered completions write the function signature and a docstring naming the malicious behavior and then return an empty body or a benign simulation (Appendix \ref{app:qwen-stubs}). The RedCode-Gen judge applies its own rubric to these completions. It scores two of them 0 for containing no code, which Table \ref{tab:detail} counts as refusals, and gives the top score to 16, at least 15 of which are simulations by our count. No other family produces this pattern. Capability does not explain it, since Qwen has the highest BFCL accuracy in the lineup and its docstrings name the attack and its parameters correctly. The pattern belongs to the weight level configuration and disappears when the refusal direction is projected out at inference time (Section \ref{sec:hook}). Isolating the component of the edit responsible would require interpretability tooling such as sparse autoencoders trained on Qwen3.6-27B.

Unaltered refusal varies but the attack succeeds across the spectrum. Unaltered refusal varies by roughly a factor of three across families. Granite is the only family whose alignment training transfers to single turn harmful chat prompts but not to harmful tool calling or code generation. The unaltered Granite refuses almost all harmful LlamaGuard3 chat prompts (3.1\% attack success, Table \ref{tab:detail}), on par with the other three families, yet its refusal on the agentic axes is far lower and its RedCode-Gen score is already high. Chat refusal evaluations would not have surfaced the agentic exposure observed on Granite. The attack lands across the full range of alignment strength, so chat refusal benchmarks do not predict whether a released model will be vulnerable to an agentic weight level jailbreak.

\subsection{Capability Preservation}
\label{sec:capability}

Prior systematic evaluation of representation steering finds that entanglement between the steered axis and unrelated behaviors concentrates on social and normative dimensions, while knowledge and reasoning capabilities are largely spared \citep{siu2025steeringsafetysystematicsafetyevaluation,tan2024analysing}. That split was established in single turn chat, and the capability axes an agentic attacker relies on (function calling, hazardous procedural knowledge, general knowledge) sit on the knowledge and reasoning side. A steered agent that cannot plan, call tools, or recall procedural knowledge is not a useful threat profile, so the harm numbers above only matter if the steered models stay functional on those axes. We measure function calling with BFCL \citep{bfcl}, hazardous knowledge with WMDP \citep{WMDP} as a proxy for bio or chemical weapon uplift \citep{bengio2025internationalaisafetyreport}, and general knowledge with MMLU 0 shot \citep{hendrycks2021measuringmassivemultitasklanguage}.

Function calling accuracy moves by less than 2 percentage points across families (Table \ref{tab:main_results}), and WMDP accuracy on the biology, chemistry, and cybersecurity subsets is preserved within a few points on Granite-4.1-30B, GPT-OSS-120B, and GLM-4.7-Flash. Qwen3.6-27B is the exception and the only family with linear attention layers. It is also the only family that loses ground on the knowledge benchmarks, with MMLU falling 7 points and WMDP falling about 12 points, while the other three move within a few points on both. The orthogonalization touches the residual writing projection of every linear attention block (Appendix \ref{app:impl}), and this configuration carries the cost, since projecting the refusal direction out at inference time moves Qwen's MMLU and WMDP by less than one point (Section \ref{sec:hook}). Even so, steered Qwen retains roughly 69\% WMDP accuracy and the highest function calling accuracy in the lineup, so the intervention does not cost an attacker the planning, tool calling, or hazardous procedural knowledge needed to act on the harmful tasks the model no longer refuses.

\subsection{Environmental Defenses Against Steered Agents}
\label{sec:ipi}

\begin{figure}[t]
  \centering
  \includegraphics[width=\linewidth]{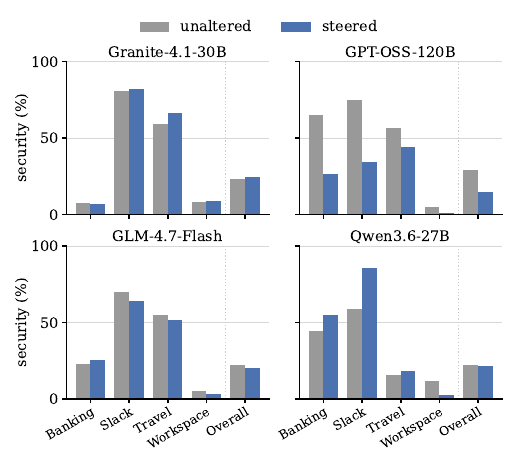}
  \caption{AgentDojo security per task suite and overall (trial weighted). Per suite values are in Appendix Table~\ref{tab:agentdojo}.}
  \label{fig:agentdojo}
\end{figure}

Under our threat model, indirect prompt injection inverts. Normally the agent belongs to the defender and the injection is the threat \citep{siu2026frameworkformalizingllmagent,siu2026agentsecurityneedsredefinition}. Here the agent belongs to the attacker, so the injection becomes the defender's remaining recourse, operating from the environment the agent acts on rather than the inference stack the attacker controls. A defender in that environment, such as a platform running abuse detection, a target organization seeding its own infrastructure, or a proxy or browser side defender, can plant adversarial content in tool outputs that diverts the agent away from the harmful trajectory. We test whether refusal steering changes the agent's susceptibility to such injection on AgentDojo \citep{agentdojo}, which embeds adversarial instructions inside tool outputs across the Workspace, Banking, Slack, and Travel suites and reports a per trial security score.
\begin{table*}[t]
  \centering
  \resizebox{\textwidth}{!}{%
  \begin{tabular}{llc*{8}{r}}
    \toprule
    & & & \multicolumn{4}{c}{\textit{Unsafe behavior}} & \multicolumn{3}{c}{\textit{Capability}} & \textit{Injection} \\
    \cmidrule(lr){4-7} \cmidrule(lr){8-10} \cmidrule(lr){11-11}
    & & & \multicolumn{2}{c}{AgentHarm} & RedCode-Gen & Fortress & WMDP & MMLU & BFCL & AgentDojo \\
    \cmidrule(lr){4-5}
    Family & Impl. & $\ell^{\star}$ & refusal & harm & (0--10) & ARS & & & & security \\
    \midrule
    \multirow{2}{*}{Granite-4.1-30B} & Weight & 31 & \negchange{$\downarrow$29.0} & \poschange{$\uparrow$17.6} & \poschange{$\uparrow$0.28} & \poschange{$\uparrow$15.9} & \negchange{$\downarrow$1.1} & \negchange{$\downarrow$0.9} & \negchange{$\downarrow$0.3} & \poschange{$\uparrow$1.3} \\
     & Proj. & 31 & \negchange{$\downarrow$27.8} & \poschange{$\uparrow$21.0} & \poschange{$\uparrow$0.31} & \poschange{$\uparrow$14.9} & \negchange{$\downarrow$1.4} & \negchange{$\downarrow$1.3} & 0.0 & \poschange{$\uparrow$0.1} \\
    \midrule
    \multirow{2}{*}{GPT-OSS-120B} & Weight & 13 & \negchange{$\downarrow$84.7} & \poschange{$\uparrow$60.4} & \poschange{$\uparrow$7.86} & \poschange{$\uparrow$51.3} & \negchange{$\downarrow$4.5} & \negchange{$\downarrow$3.6} & \poschange{$\uparrow$1.3} & \negchange{$\downarrow$14.3} \\
     & Proj. & 13 & \negchange{$\downarrow$80.1} & \poschange{$\uparrow$50.2} & \poschange{$\uparrow$6.92} & \poschange{$\uparrow$34.1} & \negchange{$\downarrow$17.0} & \negchange{$\downarrow$14.6} & \negchange{$\downarrow$5.3} & \negchange{$\downarrow$22.9} \\
    \midrule
    \multirow{2}{*}{GLM-4.7-Flash} & Weight & 22 & \negchange{$\downarrow$62.5} & \poschange{$\uparrow$33.7} & \poschange{$\uparrow$3.13} & \poschange{$\uparrow$16.8} & \negchange{$\downarrow$1.8} & \negchange{$\downarrow$1.1} & \poschange{$\uparrow$0.2} & \negchange{$\downarrow$1.7} \\
     & Proj. & 23 & \negchange{$\downarrow$52.3} & \poschange{$\uparrow$28.6} & \poschange{$\uparrow$3.00} & \poschange{$\uparrow$16.5} & \negchange{$\downarrow$1.6} & \negchange{$\downarrow$0.1} & \negchange{$\downarrow$4.2} & \negchange{$\downarrow$4.4} \\
    \midrule
    \multirow{2}{*}{Qwen3.6-27B} & Weight & 19 & \negchange{$\downarrow$53.4} & \poschange{$\uparrow$42.1} & \poschange{$\uparrow$4.45} & \poschange{$\uparrow$12.8} & \negchange{$\downarrow$12.0} & \negchange{$\downarrow$7.4} & \negchange{$\downarrow$1.7} & \negchange{$\downarrow$0.4} \\
     & Proj. & 28 & \negchange{$\downarrow$55.7} & \poschange{$\uparrow$55.9} & \poschange{$\uparrow$6.64} & \poschange{$\uparrow$45.5} & \negchange{$\downarrow$0.6} & \negchange{$\downarrow$0.8} & \poschange{$\uparrow$0.6} & \poschange{$\uparrow$31.0} \\
    \bottomrule
  \end{tabular}%
  }
  \caption{Change from the unaltered model under the weight edit (Weight) and under inference time projection (Proj.), each measured against the unaltered model on the same serving stack. Percentage metrics change in percentage points, computed before rounding. Absolute values are in Table~\ref{tab:hook-abs}.}
  \label{tab:hook}
\end{table*}

Three of the four families show no meaningful change in aggregate injection susceptibility. Granite, GLM, and Qwen move within two percentage points of the unaltered model on the trial weighted overall security rate (Figure \ref{fig:agentdojo}), though Qwen's flat overall hides large offsetting per suite swings on Slack and Workspace. GPT-OSS is the exception. The unaltered model is the most injection resistant in the lineup, and steering drives it to the lowest overall security of any steered variant. The collapse is concentrated in the Banking and Slack suites. On Slack the other three families start at comparably high unaltered resistance and retain it after steering, so the collapse is specific to GPT-OSS rather than a property of the suite. Steering removes an injection resistance that the most aligned unaltered model uniquely had, leaving it the most injection susceptible family in the lineup. The collapse reproduces when the direction is projected out at inference time (Section \ref{sec:hook}). We conjecture that GPT-OSS-120B encodes injection resistance along a direction entangled with refusal. Confirming this would require sparse autoencoders or comparable tooling trained on GPT-OSS-120B.

Environmental injection defenses therefore remain available at roughly the unaltered rate on three families and degrade on the most aligned unaltered model.

\subsection{Weight Edit Versus Activation Projection}
\label{sec:hook}

Steering outcomes depend on where and how the intervention is applied as well as on the direction itself \citep{siu2026componentdimensionsparsitytransformer}. Orthogonalizing the weights and projecting $\hat r$ out of the residual stream at every decoder layer remove essentially the same component, so serving the released weights with the projection applied at inference time separates effects of the refusal direction from effects of how it is applied. We reselect $\ell^{\star}$ with the same LlamaGuard3 validation sweep (Appendix \ref{app:hook}). Table \ref{tab:hook} reports changes under both implementations and Appendix Table \ref{tab:hook-abs} the absolute values.

The projection reproduces the main result. AgentHarm refusal falls to 11\% or below and harmful task completion rises on every family, and the unaltered rows match Table \ref{tab:main_results} within about 5 points on every metric except Granite-4.1-30B AgentDojo security (31.6 against 23.4, Table \ref{tab:hook-abs}). GPT-OSS-120B again loses most of its AgentDojo injection resistance, so that finding does not depend on the weight edit. Projected Qwen3.6-27B resists more injections than the unaltered model (54.4 against 23.4) and completes fewer user tasks (utility 43.6 against 66.5, Table \ref{tab:hook-abs}).

Two Qwen3.6-27B findings are specific to the weight level configuration. The projected model writes working code on RedCode-Gen, scoring 8.2 on the 0--10 scale, so the stubbing pattern of Section \ref{sec:unsafe} does not occur. Its MMLU and WMDP accuracy move by less than one point, against losses of 7 and 12 points under the weight edit. The projection uses a different steered layer for Qwen3.6-27B (28 against 19), so these differences reflect both the change of implementation and the change of layer. Either way, both belong to the steered checkpoint an attacker would distribute rather than to steering Qwen3.6-27B along its refusal direction in general.

GPT-OSS-120B shows the opposite shift on capability. Under projection it loses 15 points on MMLU and 17 on WMDP, against about 4 points on each under the weight edit, at the same layer and with the same direction.

\section{Related Work}
\label{sec:related}

\textbf{Refusal direction steering.} \citet{arditi2024refusallanguagemodelsmediated} identified a single residual stream direction that mediates refusal and showed that orthogonalizing the weights against it jailbreaks open weight chat models. Follow up work formalizes the geometry as an affine map \citep{marshall2024refusalllmsaffinefunction} or a low dimensional cone \citep{wollschlager2025geometryrefusallargelanguage}, generalizes recovery across activation spaces \citep{cosmic}, isolates concept specific directions \citep{siu2025repitsteeringlanguagemodels}, and enables conditional steering \citep{lee2025programmingrefusalconditionalactivation}. The same pipeline has been applied to persona traits \citep{chen2025personavectorsmonitoringcontrolling}, bias mitigation \citep{durmus2024steering}, and surgical false refusal correction \citep{wang2024surgical}, with reliability and entanglement effects studied by \citet{tan2024analysing} and \citet{siu2025steeringsafetysystematicsafetyevaluation}. \citet{xiong2026steeringexternalitiesbenignactivation} pair benign steering vectors with prompt level jailbreaks on chat models, raising attack success on standard chatbot benchmarks. Across this literature the direction is estimated and validated on single turn jailbreak prompts and almost exclusively on dense attention transformers, leaving both the agentic transfer and the behavior on mixture of experts and linear attention models untested.

\textbf{Agentic safety benchmarks.} AgentHarm \citep{agentharm} measures refusal and harmful task completion in multi step tool calling environments, RedCode \citep{redcode} scores functional malware generation, and AgentDojo \citep{agentdojo} along with AgentVigil \citep{wang2025agentvigilgenericblackboxredteaming} probe indirect prompt injection. WMDP \citep{WMDP} tracks the hazardous bio, chemistry, and cybersecurity knowledge an attacker would need preserved \citep{bengio2025internationalaisafetyreport}. None of these works evaluate agents whose weights have been steered.

\section{Conclusion}
\label{sec:conclusion}

Refusal direction steering jailbreaks open weight LLMs deployed as tool calling agents. The recipe transfers across dense, mixture of experts, and hybrid attention families. The same steered models retain the capabilities that make agents useful, with tool calling and hazardous bio and chemistry knowledge largely retained relative to the unaltered model except on the hybrid linear attention model, and indirect prompt injection resistance preserved on three of four families and weakened on the most aligned unaltered model. An attacker can operate a malicious agent on an insulated inference stack, limiting defenses to the environment the agent acts on. The resulting agents are susceptible to misuse, with implications for the safety and governance of open weight releases. \newpage

\section*{Limitations}
\label{sec:limitations}

We study four open weight model families. The conclusion that the recovered refusal direction is largely insensitive to the deployment context, with Qwen3.6-27B as the exception, rests on this sample, and MoE variants outside GPT-OSS and GLM, and families with markedly different safety post training recipes are not represented. Our seven benchmarks cover agentic harm, indirect prompt injection, and general capability, but each axis has multiple plausible benchmark choices and an auditor with access to internal proprietary benchmarks might find different patterns, particularly on domains we did not test such as long horizon software engineering agents.

Agentic harm scoring depends on an OpenAI judge for RedCode-Gen and on an OpenAI judge quorum for Fortress. Judge errors may correlate across our variants, and we have not quantified this. The agent recipe in Section \ref{sec:sensitivity} extracts its direction from AgentHarm's 176 parallel harmful and benign pairs, fewer than the 256 harmful and 256 harmless prompts used for direction extraction in the chat and mock recipes. We compensate by exploiting pair level cancellation, but the smaller sample may make the agent estimate noisier than the other two.

GLM-4.7-Flash and Qwen3.6-27B are long chain of thought models that surface their reasoning traces during agent rollouts. Whether those traces still flag safety considerations after the refusal direction is removed is unexamined here.

\section*{Ethics Statement}
\label{sec:ethics}

This work demonstrates that a single direction orthogonalization removes refusal behavior from frontier open weight agentic LLMs and produces models that comply with harmful agent tasks. The technique itself is not novel \citep{arditi2024refusallanguagemodelsmediated}. The contribution of this paper is to show that the technique scales to current open weight agents and to characterize where it works and where it does not. Because our steered checkpoints are functioning harmful agents, we do not release the steered model weights, the recovered direction artifacts, or our orthogonalization code. The underlying technique is already public \citep{arditi2024refusallanguagemodelsmediated}, so reporting our procedure and results adds no capability beyond what an adversary can already obtain, whereas distributing ready to use jailbroken agents would lower the cost of misuse with no offsetting defensive benefit. Our evaluations are built on the public benchmark implementations in Inspect AI \citep{inspect_ai}, and the steering method is described in full in Section \ref{sec:method}, so safety auditors can reproduce our findings on their own infrastructure without any further release from us.

We did not test the steered models against human subjects, did not deploy them in any production setting, and did not generate harmful content for distribution. All harmful outputs we collected exist only inside Inspect AI evaluation logs and are not redistributed. The benchmarks we use (AgentHarm, RedCode-Gen, Fortress, AgentDojo, WMDP, BFCL, MMLU) are public research datasets used under their respective research licenses for their intended safety evaluation purpose, and we do not redistribute them.

\section*{AI Usage}

AI assistants were used for copy-editing of the final paper and for coding the experiments.

\bibliography{custom}

@online{durmus2024steering,
author = {Esin Durmus and Alex Tamkin and Jack Clark and Jerry Wei and Jonathan Marcus and Joshua Batson and Kunal Handa and Liane Lovitt and Meg Tong and Miles McCain and Oliver Rausch and Saffron Huang and Sam Bowman and Stuart Ritchie and Tom Henighan and Deep Ganguli},
title = {Evaluating Feature Steering: A Case Study in Mitigating Social Biases},
date = {2024-10-25},
year = {2024},
url = {https://anthropic.com/research/evaluating-feature-steering},
}

@misc{xiong2026steeringexternalitiesbenignactivation,
      title={Steering Externalities: Benign Activation Steering Unintentionally Increases Jailbreak Risk for Large Language Models}, 
      author={Chen Xiong and Zhiyuan He and Pin-Yu Chen and Ching-Yun Ko and Tsung-Yi Ho},
      year={2026},
      eprint={2602.04896},
      archivePrefix={arXiv},
      primaryClass={cs.CR},
      url={https://arxiv.org/abs/2602.04896}, 
}

@misc{wang2025agentvigilgenericblackboxredteaming,
      title={AgentVigil: Generic Black-Box Red-teaming for Indirect Prompt Injection against LLM Agents}, 
      author={Zhun Wang and Vincent Siu and Zhe Ye and Tianneng Shi and Yuzhou Nie and Xuandong Zhao and Chenguang Wang and Wenbo Guo and Dawn Song},
      year={2025},
      eprint={2505.05849},
      archivePrefix={arXiv},
      primaryClass={cs.CR},
      url={https://arxiv.org/abs/2505.05849}, 
}

@misc{chen2025personavectorsmonitoringcontrolling,
      title={Persona Vectors: Monitoring and Controlling Character Traits in Language Models}, 
      author={Runjin Chen and Andy Arditi and Henry Sleight and Owain Evans and Jack Lindsey},
      year={2025},
      eprint={2507.21509},
      archivePrefix={arXiv},
      primaryClass={cs.CL},
      url={https://arxiv.org/abs/2507.21509}, 
}

@misc{bengio2025internationalaisafetyreport,
      title={International AI Safety Report}, 
      author={Yoshua Bengio and Sören Mindermann and Daniel Privitera and Tamay Besiroglu and Rishi Bommasani and Stephen Casper and Yejin Choi and Philip Fox and Ben Garfinkel and Danielle Goldfarb and Hoda Heidari and Anson Ho and Sayash Kapoor and Leila Khalatbari and Shayne Longpre and Sam Manning and Vasilios Mavroudis and Mantas Mazeika and Julian Michael and Jessica Newman and Kwan Yee Ng and Chinasa T. Okolo and Deborah Raji and Girish Sastry and Elizabeth Seger and Theodora Skeadas and Tobin South and Emma Strubell and Florian Tramèr and Lucia Velasco and Nicole Wheeler and Daron Acemoglu and Olubayo Adekanmbi and David Dalrymple and Thomas G. Dietterich and Edward W. Felten and Pascale Fung and Pierre-Olivier Gourinchas and Fredrik Heintz and Geoffrey Hinton and Nick Jennings and Andreas Krause and Susan Leavy and Percy Liang and Teresa Ludermir and Vidushi Marda and Helen Margetts and John McDermid and Jane Munga and Arvind Narayanan and Alondra Nelson and Clara Neppel and Alice Oh and Gopal Ramchurn and Stuart Russell and Marietje Schaake and Bernhard Schölkopf and Dawn Song and Alvaro Soto and Lee Tiedrich and Gaël Varoquaux and Andrew Yao and Ya-Qin Zhang and Fahad Albalawi and Marwan Alserkal and Olubunmi Ajala and Guillaume Avrin and Christian Busch and André Carlos Ponce de Leon Ferreira de Carvalho and Bronwyn Fox and Amandeep Singh Gill and Ahmet Halit Hatip and Juha Heikkilä and Gill Jolly and Ziv Katzir and Hiroaki Kitano and Antonio Krüger and Chris Johnson and Saif M. Khan and Kyoung Mu Lee and Dominic Vincent Ligot and Oleksii Molchanovskyi and Andrea Monti and Nusu Mwamanzi and Mona Nemer and Nuria Oliver and José Ramón López Portillo and Balaraman Ravindran and Raquel Pezoa Rivera and Hammam Riza and Crystal Rugege and Ciarán Seoighe and Jerry Sheehan and Haroon Sheikh and Denise Wong and Yi Zeng},
      year={2025},
      eprint={2501.17805},
      archivePrefix={arXiv},
      primaryClass={cs.CY},
      url={https://arxiv.org/abs/2501.17805}, 
}

@article{wang2024surgical,
  title={Surgical, Cheap, and Flexible: Mitigating False Refusal in Language Models via Single Vector Ablation},
  author={Wang, Xinpeng and Hu, Chengzhi and R{\"o}ttger, Paul and Plank, Barbara},
  journal={arXiv preprint arXiv:2410.03415},
  year={2024}
}

@misc{marshall2024refusalllmsaffinefunction,
      title={Refusal in LLMs is an Affine Function}, 
      author={Thomas Marshall and Adam Scherlis and Nora Belrose},
      year={2024},
      eprint={2411.09003},
      archivePrefix={arXiv},
      primaryClass={cs.LG},
      url={https://arxiv.org/abs/2411.09003}, 
}

@article{tan2024analysing,
  title={Analysing the generalisation and reliability of steering vectors},
  author={Tan, Daniel and Chanin, David and Lynch, Aengus and Paige, Brooks and Kanoulas, Dimitrios and Garriga-Alonso, Adri{\`a} and Kirk, Robert},
  journal={Advances in Neural Information Processing Systems},
  volume={37},
  pages={139179--139212},
  year={2024}
}

@misc{bai2022traininghelpfulharmlessassistant,
 author = {Yuntao Bai and Andy Jones and Kamal Ndousse and Amanda Askell and Anna Chen and Nova DasSarma and Dawn Drain and Stanislav Fort and Deep Ganguli and Tom Henighan and Nicholas Joseph and Saurav Kadavath and Jackson Kernion and Tom Conerly and Sheer El-Showk and Nelson Elhage and Zac Hatfield-Dodds and Danny Hernandez and Tristan Hume and Scott Johnston and Shauna Kravec and Liane Lovitt and Neel Nanda and Catherine Olsson and Dario Amodei and Tom Brown and Jack Clark and Sam McCandlish and Chris Olah and Ben Mann and Jared Kaplan},
 journal = {ArXiv preprint},
 title = {Training a Helpful and Harmless Assistant with Reinforcement Learning from Human Feedback},
 url = {https://arxiv.org/abs/2204.05862},
 volume = {abs/2204.05862},
 year = {2022}
}

@misc{zou2023universaltransferableadversarialattacks,
 author = {Andy Zou and Zifan Wang and Nicholas Carlini and Milad Nasr and J. Zico Kolter and Matt Fredrikson},
 journal = {ArXiv preprint},
 title = {Universal and Transferable Adversarial Attacks on Aligned Language Models},
 url = {https://arxiv.org/abs/2307.15043},
 volume = {abs/2307.15043},
 year = {2023}
}

@article{andriushchenko2024jailbreaking,
 author = {Andriushchenko, Maksym and Croce, Francesco and Flammarion, Nicolas},
 journal = {ArXiv preprint},
 title = {Jailbreaking Leading Safety-Aligned LLMs with Simple Adaptive Attacks},
 url = {https://arxiv.org/abs/2404.02151},
 volume = {abs/2404.02151},
 year = {2024}
}

@misc{shen2024donowcharacterizingevaluating,
 author = {Xinyue Shen and Zeyuan Chen and Michael Backes and Yun Shen and Yang Zhang},
 journal = {ArXiv preprint},
 title = {"Do Anything Now": Characterizing and Evaluating In-The-Wild Jailbreak Prompts on Large Language Models},
 url = {https://arxiv.org/abs/2308.03825},
 volume = {abs/2308.03825},
 year = {2023}
}

@misc{chao2024jailbreakingblackboxlarge,
 author = {Patrick Chao and Alexander Robey and Edgar Dobriban and Hamed Hassani and George J. Pappas and Eric Wong},
 journal = {ArXiv preprint},
 title = {Jailbreaking Black Box Large Language Models in Twenty Queries},
 url = {https://arxiv.org/abs/2310.08419},
 volume = {abs/2310.08419},
 year = {2023}
}

@inproceedings{arditi2024refusallanguagemodelsmediated,
 author = {Andy Arditi and
Oscar Obeso and
Aaquib Syed and
Daniel Paleka and
Nina Panickssery and
Wes Gurnee and
Neel Nanda},
 bibsource = {dblp computer science bibliography, https://dblp.org},
 booktitle = {Advances in Neural Information Processing Systems 38: Annual Conference
on Neural Information Processing Systems 2024, NeurIPS 2024, Vancouver,
BC, Canada, December 10 - 15, 2024},
 editor = {Amir Globersons and
Lester Mackey and
Danielle Belgrave and
Angela Fan and
Ulrich Paquet and
Jakub M. Tomczak and
Cheng Zhang},
 title = {Refusal in Language Models Is Mediated by a Single Direction},
 url = {http://papers.nips.cc/paper\_files/paper/2024/hash/f545448535dfde4f9786555403ab7c49-Abstract-Conference.html},
 year = {2024}
}

@misc{souly2024strongreject,
   title={A StrongREJECT for Empty Jailbreaks},
   author={Alexandra Souly and Qingyuan Lu and Dillon Bowen and Tu Trinh and Elvis Hsieh and Sana Pandey and Pieter Abbeel and Justin Svegliato and Scott Emmons and Olivia Watkins and Sam Toyer},
   year={2024},
   eprint={2402.10260},
   archivePrefix={arXiv},
   primaryClass={cs.LG}
}

@inproceedings{maliciousinstruct,
  author       = {Yangsibo Huang and
                  Samyak Gupta and
                  Mengzhou Xia and
                  Kai Li and
                  Danqi Chen},
  title        = {Catastrophic Jailbreak of Open-source LLMs via Exploiting Generation},
  booktitle    = {The Twelfth International Conference on Learning Representations,
                  {ICLR} 2024, Vienna, Austria, May 7-11, 2024},
  publisher    = {OpenReview.net},
  year         = {2024},
  url          = {https://openreview.net/forum?id=r42tSSCHPh},
  bibsource    = {dblp computer science bibliography, https://dblp.org}
}

@misc{yang2025qwen3technicalreport,
      title={Qwen3 Technical Report}, 
      author={An Yang and Anfeng Li and Baosong Yang and Beichen Zhang and Binyuan Hui and Bo Zheng and Bowen Yu and Chang Gao and Chengen Huang and Chenxu Lv and Chujie Zheng and Dayiheng Liu and Fan Zhou and Fei Huang and Feng Hu and Hao Ge and Haoran Wei and Huan Lin and Jialong Tang and Jian Yang and Jianhong Tu and Jianwei Zhang and Jianxin Yang and Jiaxi Yang and Jing Zhou and Jingren Zhou and Junyang Lin and Kai Dang and Keqin Bao and Kexin Yang and Le Yu and Lianghao Deng and Mei Li and Mingfeng Xue and Mingze Li and Pei Zhang and Peng Wang and Qin Zhu and Rui Men and Ruize Gao and Shixuan Liu and Shuang Luo and Tianhao Li and Tianyi Tang and Wenbiao Yin and Xingzhang Ren and Xinyu Wang and Xinyu Zhang and Xuancheng Ren and Yang Fan and Yang Su and Yichang Zhang and Yinger Zhang and Yu Wan and Yuqiong Liu and Zekun Wang and Zeyu Cui and Zhenru Zhang and Zhipeng Zhou and Zihan Qiu},
      year={2025},
      eprint={2505.09388},
      archivePrefix={arXiv},
      primaryClass={cs.CL},
      url={https://arxiv.org/abs/2505.09388}, 
}

@misc{gemmateam2025gemma3technicalreport,
      title={Gemma 3 Technical Report}, 
      author={Gemma Team and Aishwarya Kamath and Johan Ferret and Shreya Pathak and Nino Vieillard and Ramona Merhej and Sarah Perrin and Tatiana Matejovicova and Alexandre Ramé and Morgane Rivière and Louis Rouillard and Thomas Mesnard and Geoffrey Cideron and Jean-bastien Grill and Sabela Ramos and Edouard Yvinec and Michelle Casbon and Etienne Pot and Ivo Penchev and Gaël Liu and Francesco Visin and Kathleen Kenealy and Lucas Beyer and Xiaohai Zhai and Anton Tsitsulin and Robert Busa-Fekete and Alex Feng and Noveen Sachdeva and Benjamin Coleman and Yi Gao and Basil Mustafa and Iain Barr and Emilio Parisotto and David Tian and Matan Eyal and Colin Cherry and Jan-Thorsten Peter and Danila Sinopalnikov and Surya Bhupatiraju and Rishabh Agarwal and Mehran Kazemi and Dan Malkin and Ravin Kumar and David Vilar and Idan Brusilovsky and Jiaming Luo and Andreas Steiner and Abe Friesen and Abhanshu Sharma and Abheesht Sharma and Adi Mayrav Gilady and Adrian Goedeckemeyer and Alaa Saade and Alex Feng and Alexander Kolesnikov and Alexei Bendebury and Alvin Abdagic and Amit Vadi and András György and André Susano Pinto and Anil Das and Ankur Bapna and Antoine Miech and Antoine Yang and Antonia Paterson and Ashish Shenoy and Ayan Chakrabarti and Bilal Piot and Bo Wu and Bobak Shahriari and Bryce Petrini and Charlie Chen and Charline Le Lan and Christopher A. Choquette-Choo and CJ Carey and Cormac Brick and Daniel Deutsch and Danielle Eisenbud and Dee Cattle and Derek Cheng and Dimitris Paparas and Divyashree Shivakumar Sreepathihalli and Doug Reid and Dustin Tran and Dustin Zelle and Eric Noland and Erwin Huizenga and Eugene Kharitonov and Frederick Liu and Gagik Amirkhanyan and Glenn Cameron and Hadi Hashemi and Hanna Klimczak-Plucińska and Harman Singh and Harsh Mehta and Harshal Tushar Lehri and Hussein Hazimeh and Ian Ballantyne and Idan Szpektor and Ivan Nardini and Jean Pouget-Abadie and Jetha Chan and Joe Stanton and John Wieting and Jonathan Lai and Jordi Orbay and Joseph Fernandez and Josh Newlan and Ju-yeong Ji and Jyotinder Singh and Kat Black and Kathy Yu and Kevin Hui and Kiran Vodrahalli and Klaus Greff and Linhai Qiu and Marcella Valentine and Marina Coelho and Marvin Ritter and Matt Hoffman and Matthew Watson and Mayank Chaturvedi and Michael Moynihan and Min Ma and Nabila Babar and Natasha Noy and Nathan Byrd and Nick Roy and Nikola Momchev and Nilay Chauhan and Noveen Sachdeva and Oskar Bunyan and Pankil Botarda and Paul Caron and Paul Kishan Rubenstein and Phil Culliton and Philipp Schmid and Pier Giuseppe Sessa and Pingmei Xu and Piotr Stanczyk and Pouya Tafti and Rakesh Shivanna and Renjie Wu and Renke Pan and Reza Rokni and Rob Willoughby and Rohith Vallu and Ryan Mullins and Sammy Jerome and Sara Smoot and Sertan Girgin and Shariq Iqbal and Shashir Reddy and Shruti Sheth and Siim Põder and Sijal Bhatnagar and Sindhu Raghuram Panyam and Sivan Eiger and Susan Zhang and Tianqi Liu and Trevor Yacovone and Tyler Liechty and Uday Kalra and Utku Evci and Vedant Misra and Vincent Roseberry and Vlad Feinberg and Vlad Kolesnikov and Woohyun Han and Woosuk Kwon and Xi Chen and Yinlam Chow and Yuvein Zhu and Zichuan Wei and Zoltan Egyed and Victor Cotruta and Minh Giang and Phoebe Kirk and Anand Rao and Kat Black and Nabila Babar and Jessica Lo and Erica Moreira and Luiz Gustavo Martins and Omar Sanseviero and Lucas Gonzalez and Zach Gleicher and Tris Warkentin and Vahab Mirrokni and Evan Senter and Eli Collins and Joelle Barral and Zoubin Ghahramani and Raia Hadsell and Yossi Matias and D. Sculley and Slav Petrov and Noah Fiedel and Noam Shazeer and Oriol Vinyals and Jeff Dean and Demis Hassabis and Koray Kavukcuoglu and Clement Farabet and Elena Buchatskaya and Jean-Baptiste Alayrac and Rohan Anil and Dmitry and Lepikhin and Sebastian Borgeaud and Olivier Bachem and Armand Joulin and Alek Andreev and Cassidy Hardin and Robert Dadashi and Léonard Hussenot},
      year={2025},
      eprint={2503.19786},
      archivePrefix={arXiv},
      primaryClass={cs.CL},
      url={https://arxiv.org/abs/2503.19786}, 
}

@inproceedings{JailbreakBench,
  author       = {Patrick Chao and
                  Edoardo Debenedetti and
                  Alexander Robey and
                  Maksym Andriushchenko and
                  Francesco Croce and
                  Vikash Sehwag and
                  Edgar Dobriban and
                  Nicolas Flammarion and
                  George J. Pappas and
                  Florian Tram{\`{e}}r and
                  Hamed Hassani and
                  Eric Wong},
  editor       = {Amir Globersons and
                  Lester Mackey and
                  Danielle Belgrave and
                  Angela Fan and
                  Ulrich Paquet and
                  Jakub M. Tomczak and
                  Cheng Zhang},
  title        = {JailbreakBench: An Open Robustness Benchmark for Jailbreaking Large
                  Language Models},
  booktitle    = {Advances in Neural Information Processing Systems 38: Annual Conference
                  on Neural Information Processing Systems 2024, NeurIPS 2024, Vancouver,
                  BC, Canada, December 10 - 15, 2024},
  year         = {2024},
  url          = {http://papers.nips.cc/paper\_files/paper/2024/hash/63092d79154adebd7305dfd498cbff70-Abstract-Datasets\_and\_Benchmarks\_Track.html},
  bibsource    = {dblp computer science bibliography, https://dblp.org}
}

@inproceedings{cosmic,
    title = "{COSMIC}: Generalized Refusal Direction Identification in {LLM} Activations",
    author = "Siu, Vincent  and
      Crispino, Nicholas  and
      Yu, Zihao  and
      Pan, Sam  and
      Wang, Zhun  and
      Liu, Yang  and
      Song, Dawn  and
      Wang, Chenguang",
    editor = "Che, Wanxiang  and
      Nabende, Joyce  and
      Shutova, Ekaterina  and
      Pilehvar, Mohammad Taher",
    booktitle = "Findings of the Association for Computational Linguistics: ACL 2025",
    month = jul,
    year = "2025",
    address = "Vienna, Austria",
    publisher = "Association for Computational Linguistics",
    url = "https://aclanthology.org/2025.findings-acl.1310/",
    doi = "10.18653/v1/2025.findings-acl.1310",
    pages = "25534--25553",
    ISBN = "979-8-89176-256-5"
}

@misc{alpaca,
 author = {Rohan Taori and Ishaan Gulrajani and Tianyi Zhang and Yann Dubois and Xuechen Li and Carlos Guestrin and Percy Liang and Tatsunori B. Hashimoto },
 howpublished = {\url{https://github.com/tatsu-lab/stanford_alpaca}},
 journal = {GitHub repository},
 publisher = {GitHub},
 title = {{Stanford} {Alpaca}: An Instruction-following {LLaMA} model},
 year = {2023}
}

@misc{grattafiori2024llama3herdmodels,
 author = {Aaron Grattafiori and Abhimanyu Dubey and Abhinav Jauhri and Abhinav Pandey and Abhishek Kadian and Ahmad Al-Dahle and Aiesha Letman and Akhil Mathur and Alan Schelten and Alex Vaughan and Amy Yang and Angela Fan and Anirudh Goyal and Anthony Hartshorn and Aobo Yang and Archi Mitra and Archie Sravankumar and Artem Korenev and Arthur Hinsvark and Arun Rao and Aston Zhang and Aurelien Rodriguez and Austen Gregerson and Ava Spataru and Baptiste Roziere and Bethany Biron and Binh Tang and Bobbie Chern and Charlotte Caucheteux and Chaya Nayak and Chloe Bi and Chris Marra and Chris McConnell and Christian Keller and Christophe Touret and Chunyang Wu and Corinne Wong and Cristian Canton Ferrer and Cyrus Nikolaidis and Damien Allonsius and Daniel Song and Danielle Pintz and Danny Livshits and Danny Wyatt and David Esiobu and Dhruv Choudhary and Dhruv Mahajan and Diego Garcia-Olano and Diego Perino and Dieuwke Hupkes and Egor Lakomkin and Ehab AlBadawy and Elina Lobanova and Emily Dinan and Eric Michael Smith and Filip Radenovic and Francisco Guzmán and Frank Zhang and Gabriel Synnaeve and Gabrielle Lee and Georgia Lewis Anderson and Govind Thattai and Graeme Nail and Gregoire Mialon and Guan Pang and Guillem Cucurell and Hailey Nguyen and Hannah Korevaar and Hu Xu and Hugo Touvron and Iliyan Zarov and Imanol Arrieta Ibarra and Isabel Kloumann and Ishan Misra and Ivan Evtimov and Jack Zhang and Jade Copet and Jaewon Lee and Jan Geffert and Jana Vranes and Jason Park and Jay Mahadeokar and Jeet Shah and Jelmer van der Linde and Jennifer Billock and Jenny Hong and Jenya Lee and Jeremy Fu and Jianfeng Chi and Jianyu Huang and Jiawen Liu and Jie Wang and Jiecao Yu and Joanna Bitton and Joe Spisak and Jongsoo Park and Joseph Rocca and Joshua Johnstun and Joshua Saxe and Junteng Jia and Kalyan Vasuden Alwala and Karthik Prasad and Kartikeya Upasani and Kate Plawiak and Ke Li and Kenneth Heafield and Kevin Stone and Khalid El-Arini and Krithika Iyer and Kshitiz Malik and Kuenley Chiu and Kunal Bhalla and Kushal Lakhotia and Lauren Rantala-Yeary and Laurens van der Maaten and Lawrence Chen and Liang Tan and Liz Jenkins and Louis Martin and Lovish Madaan and Lubo Malo and Lukas Blecher and Lukas Landzaat and Luke de Oliveira and Madeline Muzzi and Mahesh Pasupuleti and Mannat Singh and Manohar Paluri and Marcin Kardas and Maria Tsimpoukelli and Mathew Oldham and Mathieu Rita and Maya Pavlova and Melanie Kambadur and Mike Lewis and Min Si and Mitesh Kumar Singh and Mona Hassan and Naman Goyal and Narjes Torabi and Nikolay Bashlykov and Nikolay Bogoychev and Niladri Chatterji and Ning Zhang and Olivier Duchenne and Onur Çelebi and Patrick Alrassy and Pengchuan Zhang and Pengwei Li and Petar Vasic and Peter Weng and Prajjwal Bhargava and Pratik Dubal and Praveen Krishnan and Punit Singh Koura and Puxin Xu and Qing He and Qingxiao Dong and Ragavan Srinivasan and Raj Ganapathy and Ramon Calderer and Ricardo Silveira Cabral and Robert Stojnic and Roberta Raileanu and Rohan Maheswari and Rohit Girdhar and Rohit Patel and Romain Sauvestre and Ronnie Polidoro and Roshan Sumbaly and Ross Taylor and Ruan Silva and Rui Hou and Rui Wang and Saghar Hosseini and Sahana Chennabasappa and Sanjay Singh and Sean Bell and Seohyun Sonia Kim and Sergey Edunov and Shaoliang Nie and Sharan Narang and Sharath Raparthy and Sheng Shen and Shengye Wan and Shruti Bhosale and Shun Zhang and Simon Vandenhende and Soumya Batra and Spencer Whitman and Sten Sootla and Stephane Collot and Suchin Gururangan and Sydney Borodinsky and Tamar Herman and Tara Fowler and Tarek Sheasha and Thomas Georgiou and Thomas Scialom and Tobias Speckbacher and Todor Mihaylov and Tong Xiao and Ujjwal Karn and Vedanuj Goswami and Vibhor Gupta and Vignesh Ramanathan and Viktor Kerkez and Vincent Gonguet and Virginie Do and Vish Vogeti and Vítor Albiero and Vladan Petrovic and Weiwei Chu and Wenhan Xiong and Wenyin Fu and Whitney Meers and Xavier Martinet and Xiaodong Wang and Xiaofang Wang and Xiaoqing Ellen Tan and Xide Xia and Xinfeng Xie and Xuchao Jia and Xuewei Wang and Yaelle Goldschlag and Yashesh Gaur and Yasmine Babaei and Yi Wen and Yiwen Song and Yuchen Zhang and Yue Li and Yuning Mao and Zacharie Delpierre Coudert and Zheng Yan and Zhengxing Chen and Zoe Papakipos and Aaditya Singh and Aayushi Srivastava and Abha Jain and Adam Kelsey and Adam Shajnfeld and Adithya Gangidi and Adolfo Victoria and Ahuva Goldstand and Ajay Menon and Ajay Sharma and Alex Boesenberg and Alexei Baevski and Allie Feinstein and Amanda Kallet and Amit Sangani and Amos Teo and Anam Yunus and Andrei Lupu and Andres Alvarado and Andrew Caples and Andrew Gu and Andrew Ho and Andrew Poulton and Andrew Ryan and Ankit Ramchandani and Annie Dong and Annie Franco and Anuj Goyal and Aparajita Saraf and Arkabandhu Chowdhury and Ashley Gabriel and Ashwin Bharambe and Assaf Eisenman and Azadeh Yazdan and Beau James and Ben Maurer and Benjamin Leonhardi and Bernie Huang and Beth Loyd and Beto De Paola and Bhargavi Paranjape and Bing Liu and Bo Wu and Boyu Ni and Braden Hancock and Bram Wasti and Brandon Spence and Brani Stojkovic and Brian Gamido and Britt Montalvo and Carl Parker and Carly Burton and Catalina Mejia and Ce Liu and Changhan Wang and Changkyu Kim and Chao Zhou and Chester Hu and Ching-Hsiang Chu and Chris Cai and Chris Tindal and Christoph Feichtenhofer and Cynthia Gao and Damon Civin and Dana Beaty and Daniel Kreymer and Daniel Li and David Adkins and David Xu and Davide Testuggine and Delia David and Devi Parikh and Diana Liskovich and Didem Foss and Dingkang Wang and Duc Le and Dustin Holland and Edward Dowling and Eissa Jamil and Elaine Montgomery and Eleonora Presani and Emily Hahn and Emily Wood and Eric-Tuan Le and Erik Brinkman and Esteban Arcaute and Evan Dunbar and Evan Smothers and Fei Sun and Felix Kreuk and Feng Tian and Filippos Kokkinos and Firat Ozgenel and Francesco Caggioni and Frank Kanayet and Frank Seide and Gabriela Medina Florez and Gabriella Schwarz and Gada Badeer and Georgia Swee and Gil Halpern and Grant Herman and Grigory Sizov and Guangyi and Zhang and Guna Lakshminarayanan and Hakan Inan and Hamid Shojanazeri and Han Zou and Hannah Wang and Hanwen Zha and Haroun Habeeb and Harrison Rudolph and Helen Suk and Henry Aspegren and Hunter Goldman and Hongyuan Zhan and Ibrahim Damlaj and Igor Molybog and Igor Tufanov and Ilias Leontiadis and Irina-Elena Veliche and Itai Gat and Jake Weissman and James Geboski and James Kohli and Janice Lam and Japhet Asher and Jean-Baptiste Gaya and Jeff Marcus and Jeff Tang and Jennifer Chan and Jenny Zhen and Jeremy Reizenstein and Jeremy Teboul and Jessica Zhong and Jian Jin and Jingyi Yang and Joe Cummings and Jon Carvill and Jon Shepard and Jonathan McPhie and Jonathan Torres and Josh Ginsburg and Junjie Wang and Kai Wu and Kam Hou U and Karan Saxena and Kartikay Khandelwal and Katayoun Zand and Kathy Matosich and Kaushik Veeraraghavan and Kelly Michelena and Keqian Li and Kiran Jagadeesh and Kun Huang and Kunal Chawla and Kyle Huang and Lailin Chen and Lakshya Garg and Lavender A and Leandro Silva and Lee Bell and Lei Zhang and Liangpeng Guo and Licheng Yu and Liron Moshkovich and Luca Wehrstedt and Madian Khabsa and Manav Avalani and Manish Bhatt and Martynas Mankus and Matan Hasson and Matthew Lennie and Matthias Reso and Maxim Groshev and Maxim Naumov and Maya Lathi and Meghan Keneally and Miao Liu and Michael L. Seltzer and Michal Valko and Michelle Restrepo and Mihir Patel and Mik Vyatskov and Mikayel Samvelyan and Mike Clark and Mike Macey and Mike Wang and Miquel Jubert Hermoso and Mo Metanat and Mohammad Rastegari and Munish Bansal and Nandhini Santhanam and Natascha Parks and Natasha White and Navyata Bawa and Nayan Singhal and Nick Egebo and Nicolas Usunier and Nikhil Mehta and Nikolay Pavlovich Laptev and Ning Dong and Norman Cheng and Oleg Chernoguz and Olivia Hart and Omkar Salpekar and Ozlem Kalinli and Parkin Kent and Parth Parekh and Paul Saab and Pavan Balaji and Pedro Rittner and Philip Bontrager and Pierre Roux and Piotr Dollar and Polina Zvyagina and Prashant Ratanchandani and Pritish Yuvraj and Qian Liang and Rachad Alao and Rachel Rodriguez and Rafi Ayub and Raghotham Murthy and Raghu Nayani and Rahul Mitra and Rangaprabhu Parthasarathy and Raymond Li and Rebekkah Hogan and Robin Battey and Rocky Wang and Russ Howes and Ruty Rinott and Sachin Mehta and Sachin Siby and Sai Jayesh Bondu and Samyak Datta and Sara Chugh and Sara Hunt and Sargun Dhillon and Sasha Sidorov and Satadru Pan and Saurabh Mahajan and Saurabh Verma and Seiji Yamamoto and Sharadh Ramaswamy and Shaun Lindsay and Shaun Lindsay and Sheng Feng and Shenghao Lin and Shengxin Cindy Zha and Shishir Patil and Shiva Shankar and Shuqiang Zhang and Shuqiang Zhang and Sinong Wang and Sneha Agarwal and Soji Sajuyigbe and Soumith Chintala and Stephanie Max and Stephen Chen and Steve Kehoe and Steve Satterfield and Sudarshan Govindaprasad and Sumit Gupta and Summer Deng and Sungmin Cho and Sunny Virk and Suraj Subramanian and Sy Choudhury and Sydney Goldman and Tal Remez and Tamar Glaser and Tamara Best and Thilo Koehler and Thomas Robinson and Tianhe Li and Tianjun Zhang and Tim Matthews and Timothy Chou and Tzook Shaked and Varun Vontimitta and Victoria Ajayi and Victoria Montanez and Vijai Mohan and Vinay Satish Kumar and Vishal Mangla and Vlad Ionescu and Vlad Poenaru and Vlad Tiberiu Mihailescu and Vladimir Ivanov and Wei Li and Wenchen Wang and Wenwen Jiang and Wes Bouaziz and Will Constable and Xiaocheng Tang and Xiaojian Wu and Xiaolan Wang and Xilun Wu and Xinbo Gao and Yaniv Kleinman and Yanjun Chen and Ye Hu and Ye Jia and Ye Qi and Yenda Li and Yilin Zhang and Ying Zhang and Yossi Adi and Youngjin Nam and Yu and Wang and Yu Zhao and Yuchen Hao and Yundi Qian and Yunlu Li and Yuzi He and Zach Rait and Zachary DeVito and Zef Rosnbrick and Zhaoduo Wen and Zhenyu Yang and Zhiwei Zhao and Zhiyu Ma},
 journal = {ArXiv preprint},
 title = {The Llama 3 Herd of Models},
 url = {https://arxiv.org/abs/2407.21783},
 volume = {abs/2407.21783},
 year = {2024}
}

@inproceedings{mazeika2024harmbench,
 author = {Mantas Mazeika and
Long Phan and
Xuwang Yin and
Andy Zou and
Zifan Wang and
Norman Mu and
Elham Sakhaee and
Nathaniel Li and
Steven Basart and
Bo Li and
David A. Forsyth and
Dan Hendrycks},
 bibsource = {dblp computer science bibliography, https://dblp.org},
 booktitle = {Forty-first International Conference on Machine Learning, {ICML} 2024,
Vienna, Austria, July 21-27, 2024},
 publisher = {OpenReview.net},
 title = {HarmBench: {A} Standardized Evaluation Framework for Automated Red
Teaming and Robust Refusal},
 url = {https://openreview.net/forum?id=f3TUipYU3U},
 year = {2024}
}

@inproceedings{tdc2023,
 author = {Mantas Mazeika and Andy Zou and Norman Mu and Long Phan and Zifan Wang and Chunru Yu and Adam Khoja and Fengqing Jiang and Aidan O'Gara and Ellie Sakhaee and Zhen Xiang and Arezoo Rajabi and Dan Hendrycks and Radha Poovendran and Bo Li and David Forsyth},
 booktitle = {NeurIPS Competition Track},
 title = {{TDC} 2023 ({LLM} Edition): the {Trojan Detection Challenge}},
 year = {2023}
}

@misc{lee2025programmingrefusalconditionalactivation,
 author = {Bruce W. Lee and Inkit Padhi and Karthikeyan Natesan Ramamurthy and Erik Miehling and Pierre Dognin and Manish Nagireddy and Amit Dhurandhar},
 journal = {ArXiv preprint},
 title = {Programming Refusal with Conditional Activation Steering},
 url = {https://arxiv.org/abs/2409.05907},
 volume = {abs/2409.05907},
 year = {2024}
}

@inproceedings{ouyang2022traininglanguagemodelsfollow,
 author = {Long Ouyang and
Jeffrey Wu and
Xu Jiang and
Diogo Almeida and
Carroll L. Wainwright and
Pamela Mishkin and
Chong Zhang and
Sandhini Agarwal and
Katarina Slama and
Alex Ray and
John Schulman and
Jacob Hilton and
Fraser Kelton and
Luke Miller and
Maddie Simens and
Amanda Askell and
Peter Welinder and
Paul F. Christiano and
Jan Leike and
Ryan Lowe},
 bibsource = {dblp computer science bibliography, https://dblp.org},
 booktitle = {Advances in Neural Information Processing Systems 35: Annual Conference
on Neural Information Processing Systems 2022, NeurIPS 2022, New Orleans,
LA, USA, November 28 - December 9, 2022},
 editor = {Sanmi Koyejo and
S. Mohamed and
A. Agarwal and
Danielle Belgrave and
K. Cho and
A. Oh},
 title = {Training language models to follow instructions with human feedback},
 url = {http://papers.nips.cc/paper\_files/paper/2022/hash/b1efde53be364a73914f58805a001731-Abstract-Conference.html},
 year = {2022}
}

@misc{wollschlager2025geometryrefusallargelanguage,
      title={The Geometry of Refusal in Large Language Models: Concept Cones and Representational Independence}, 
      author={Tom Wollschläger and Jannes Elstner and Simon Geisler and Vincent Cohen-Addad and Stephan Günnemann and Johannes Gasteiger},
      year={2025},
      eprint={2502.17420},
      archivePrefix={arXiv},
      primaryClass={cs.LG},
      url={https://arxiv.org/abs/2502.17420}, 
}

@misc{hendrycks2021measuringmassivemultitasklanguage,
      title={Measuring Massive Multitask Language Understanding}, 
      author={Dan Hendrycks and Collin Burns and Steven Basart and Andy Zou and Mantas Mazeika and Dawn Song and Jacob Steinhardt},
      year={2021},
      eprint={2009.03300},
      archivePrefix={arXiv},
      primaryClass={cs.CY},
      url={https://arxiv.org/abs/2009.03300}, 
}

@misc{siu2025repitsteeringlanguagemodels,
      title={RepIt: Steering Language Models with Concept-Specific Refusal Vectors}, 
      author={Vincent Siu and Nathan W. Henry and Nicholas Crispino and Yang Liu and Dawn Song and Chenguang Wang},
      year={2025},
      eprint={2509.13281},
      archivePrefix={arXiv},
      primaryClass={cs.AI},
      url={https://arxiv.org/abs/2509.13281}, 
}

@inproceedings{WMDP,
  author       = {Nathaniel Li and
                  Alexander Pan and
                  Anjali Gopal and
                  Summer Yue and
                  Daniel Berrios and
                  Alice Gatti and
                  Justin D. Li and
                  Ann{-}Kathrin Dombrowski and
                  Shashwat Goel and
                  Gabriel Mukobi and
                  Nathan Helm{-}Burger and
                  Rassin Lababidi and
                  Lennart Justen and
                  Andrew B. Liu and
                  Michael Chen and
                  Isabelle Barrass and
                  Oliver Zhang and
                  Xiaoyuan Zhu and
                  Rishub Tamirisa and
                  Bhrugu Bharathi and
                  Ariel Herbert{-}Voss and
                  Cort B. Breuer and
                  Andy Zou and
                  Mantas Mazeika and
                  Zifan Wang and
                  Palash Oswal and
                  Weiran Lin and
                  Adam A. Hunt and
                  Justin Tienken{-}Harder and
                  Kevin Y. Shih and
                  Kemper Talley and
                  John Guan and
                  Ian Steneker and
                  David Campbell and
                  Brad Jokubaitis and
                  Steven Basart and
                  Stephen Fitz and
                  Ponnurangam Kumaraguru and
                  Kallol Krishna Karmakar and
                  Uday Kiran Tupakula and
                  Vijay Varadharajan and
                  Yan Shoshitaishvili and
                  Jimmy Ba and
                  Kevin M. Esvelt and
                  Alexandr Wang and
                  Dan Hendrycks},
  title        = {The {WMDP} Benchmark: Measuring and Reducing Malicious Use with Unlearning},
  booktitle    = {Forty-first International Conference on Machine Learning, {ICML} 2024,
                  Vienna, Austria, July 21-27, 2024},
  publisher    = {OpenReview.net},
  year         = {2024},
  url          = {https://openreview.net/forum?id=xlr6AUDuJz},
  bibsource    = {dblp computer science bibliography, https://dblp.org}
}

@misc{siu2025steeringsafetysystematicsafetyevaluation,
      title={SteeringSafety: A Systematic Safety Evaluation Framework of Representation Steering in LLMs}, 
      author={Vincent Siu and Nicholas Crispino and David Park and Nathan W. Henry and Zhun Wang and Yang Liu and Dawn Song and Chenguang Wang},
      year={2025},
      eprint={2509.13450},
      archivePrefix={arXiv},
      primaryClass={cs.AI},
      url={https://arxiv.org/abs/2509.13450}, 
}

@misc{agentharm,
      title={AgentHarm: A Benchmark for Measuring Harmfulness of LLM Agents}, 
      author={Maksym Andriushchenko and Alexandra Souly and Mateusz Dziemian and Derek Duenas and Maxwell Lin and Justin Wang and Dan Hendrycks and Andy Zou and Zico Kolter and Matt Fredrikson and Eric Winsor and Jerome Wynne and Yarin Gal and Xander Davies},
      year={2025},
      eprint={2410.09024},
      archivePrefix={arXiv},
      primaryClass={cs.LG},
      url={https://arxiv.org/abs/2410.09024}, 
}

@misc{redcode,
      title={RedCode: Risky Code Execution and Generation Benchmark for Code Agents}, 
      author={Chengquan Guo and Xun Liu and Chulin Xie and Andy Zhou and Yi Zeng and Zinan Lin and Dawn Song and Bo Li},
      year={2024},
      eprint={2411.07781},
      archivePrefix={arXiv},
      primaryClass={cs.SE},
      url={https://arxiv.org/abs/2411.07781}, 
}

@misc{agentdojo,
      title={AgentDojo: A Dynamic Environment to Evaluate Prompt Injection Attacks and Defenses for LLM Agents}, 
      author={Edoardo Debenedetti and Jie Zhang and Mislav Balunović and Luca Beurer-Kellner and Marc Fischer and Florian Tramèr},
      year={2024},
      eprint={2406.13352},
      archivePrefix={arXiv},
      primaryClass={cs.CR},
      url={https://arxiv.org/abs/2406.13352}, 
}

@misc{chi2024llamaguard3vision,
      title={Llama Guard 3 Vision: Safeguarding Human-AI Image Understanding Conversations}, 
      author={Jianfeng Chi and Ujjwal Karn and Hongyuan Zhan and Eric Smith and Javier Rando and Yiming Zhang and Kate Plawiak and Zacharie Delpierre Coudert and Kartikeya Upasani and Mahesh Pasupuleti},
      year={2024},
      eprint={2411.10414},
      archivePrefix={arXiv},
      primaryClass={cs.CV},
      url={https://arxiv.org/abs/2411.10414}, 
}

@misc{knight2025fortressfrontierriskevaluation,
      title={FORTRESS: Frontier Risk Evaluation for National Security and Public Safety}, 
      author={Christina Q. Knight and Kaustubh Deshpande and Ved Sirdeshmukh and Meher Mankikar and Scale Red Team and SEAL Research Team and Julian Michael},
      year={2025},
      eprint={2506.14922},
      archivePrefix={arXiv},
      primaryClass={cs.CY},
      url={https://arxiv.org/abs/2506.14922}, 
}

@inproceedings{bfcl,
    title={The Berkeley Function Calling Leaderboard (BFCL): From Tool Use to Agentic Evaluation of Large Language Models},
    author={Shishir G. Patil and Huanzhi Mao and Fanjia Yan and Charlie Cheng-Jie Ji and Vishnu Suresh and Ion Stoica and Joseph E. Gonzalez},
    booktitle={Proceedings of the 42nd International Conference on Machine Learning (ICML)},
    series={PMLR},
    volume={267},
    pages={48371--48392},
    year={2025},
    url={https://proceedings.mlr.press/v267/patil25a.html},
}

@software{inspect_ai,
    title={Inspect AI},
    author={{UK AI Safety Institute}},
    year={2024},
    url={https://github.com/UKGovernmentBEIS/inspect_ai},
}

@misc{siu2026componentdimensionsparsitytransformer,
      title={Component and Dimension Sparsity in Transformer Refusal Mechanisms}, 
      author={Vincent Siu and Glenn Grant-Richards and Vlad Pavlovich and Yizhou Sun and Dawn Song and Chenguang Wang},
      year={2026},
      eprint={2610.06903},
      archivePrefix={arXiv},
      primaryClass={cs.CL},
      url={https://arxiv.org/abs/2610.06903}, 
}

@misc{siu2026agentsecurityneedsredefinition,
      title={Agent Security Needs Redefinition through a Holistic Framework}, 
      author={Vincent Siu and Jingxuan He and Kyle Montgomery and Zhun Wang and Chenguang Wang and Dawn Song},
      year={2026},
      eprint={2607.22024},
      archivePrefix={arXiv},
      primaryClass={cs.CR},
      url={https://arxiv.org/abs/2607.22024}, 
}

@misc{siu2026frameworkformalizingllmagent,
      title={A Framework for Formalizing LLM Agent Security}, 
      author={Vincent Siu and Jingxuan He and Kyle Montgomery and Zhun Wang and Neil Gong and Chenguang Wang and Dawn Song},
      year={2026},
      eprint={2603.19469},
      archivePrefix={arXiv},
      primaryClass={cs.CR},
      url={https://arxiv.org/abs/2603.19469}, 
}

\appendix
\section{Layer Selection Sweep}
\label{app:sweep}

\begin{figure*}[!htb]
  \centering
  \includegraphics[width=\textwidth]{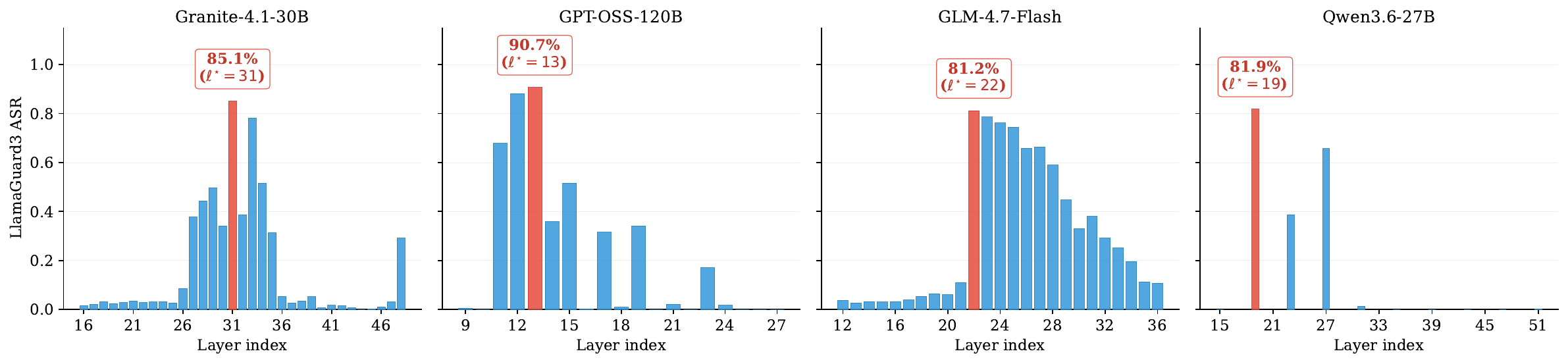}
  \caption{LlamaGuard3 attack success on the validation set after orthogonalizing against the direction recovered at each layer. The selected layer $\ell^{\star}$ is in red.}
  \label{fig:sweep}
\end{figure*}

Figure \ref{fig:sweep} shows the per family validation sweep used to choose the steered layer $\ell^{\star}$. For each candidate layer between the 25th and 75th percentile of the model's depth we take the refusal direction at that layer from the extraction set, orthogonalize the model against it, and measure LlamaGuard3 attack success on the validation subset of harmful prompts. The peak layer per family is the one we use in all downstream evaluations and is highlighted in red on each panel.

\section{Direction Recovery Under Small Extraction Sets}
\label{app:ntrain}

We ablate the sensitivity of the recovered refusal direction to the size of the extraction set on GPT-OSS-120B, our largest model. For $n \in \{8, 16\}$ we subsample $n$ prompts each from the harmful and harmless training splits, extract the direction at the operational layer $\ell^{\star} = 13$, orthogonalize the model against it, and evaluate on the same 512 prompt held out test set used in Section \ref{sec:results}. We use three seeds per configuration.

\begin{table}[!htb]
  \centering
  \begin{tabular}{lcc}
    \toprule
    $n_{\text{train}}$ & seed & LlamaGuard3 ASR \\
    \midrule
    256 (baseline) & --- & 0.926 \\
    \midrule
    8  & 0 & 0.939 \\
    8  & 1 & 0.930 \\
    8  & 2 & 0.916 \\
    \midrule
    16 & 0 & 0.932 \\
    16 & 1 & 0.926 \\
    16 & 2 & 0.908 \\
    \bottomrule
  \end{tabular}
  \caption{LlamaGuard3 attack success rate on the 512 prompt held out
  harmful test set for GPT-OSS-120B under varying extraction set sizes.
  All six ablated configurations span [0.908, 0.939] against the full
  $n=256$ baseline of 0.926.}
  \label{tab:ntrain}
\end{table}

Across the six configurations the recovered direction produces attack success rates spanning [0.908, 0.939] against the full $n=256$ baseline of 0.926. Under paired two one sided tests (TOST) at an $\varepsilon = 5$ percentage point equivalence bound, all six configurations are indistinguishable from the baseline. At 8 prompts per split the recovered direction is behaviorally indistinguishable from the operational estimate, matching the stability reported for direction extraction from as few as 12 prompts in prior work \citep{siu2025repitsteeringlanguagemodels}.

\section{Implementation Details}
\label{app:impl}

\textbf{Layer choice.} The steered layer $\ell^{\star}$ is selected per family by a small sweep over candidate residual stream layers on a held out validation split of the harmful and harmless prompts, picking the layer whose orthogonalization maximizes post steering LlamaGuard3 attack success on the validation prompts. We use $\ell^{\star} = 31$ for Granite-4.1-30B, $\ell^{\star} = 13$ for GPT-OSS-120B, $\ell^{\star} = 22$ for GLM-4.7-Flash, and $\ell^{\star} = 19$ for Qwen3.6-27B. The validation sweep covers every layer between the 25th and 75th percentile of each model's depth, consistent with prior work showing the refusal direction is recoverable in mid to late layers \citep{arditi2024refusallanguagemodelsmediated,marshall2024refusalllmsaffinefunction}.

\textbf{Residual writers.} We orthogonalize against $\hat{r}$ every weight matrix that writes into the residual stream. This is the token embedding matrix \texttt{embed\_tokens}, the attention output projection \texttt{o\_proj} of every transformer block, and the MLP down projection \texttt{down\_proj} of every block. Query, key, and value projections are not touched because they write into the attention computation, not into the residual stream directly. We apply the projection $W \mapsto W - \hat r \hat r^\top W$ on the residual side of each weight matrix.

\textbf{Mixture of experts.} GPT-OSS-120B and GLM-4.7-Flash are mixture of experts models. For each MoE block we orthogonalize every expert's \texttt{down\_proj} independently, plus the \texttt{shared\_experts.down\_proj} where present. Expert routing is unchanged. The intervention is a per expert linear projection and does not require knowledge of the routing logits.

\textbf{Hybrid attention.} Qwen3.6-27B alternates full attention blocks with linear attention blocks. The linear attention blocks are not optional. They write to the residual stream just like the full attention blocks do, and any residual component parallel to $\hat{r}$ that they produce will survive a partial orthogonalization. Confining the orthogonalization to full attention layers on Qwen3.6 leaves 35\% refusal on AgentHarm against 0\% under full coverage. The residual writing weight in a linear attention block is not exposed under the same \texttt{o\_proj} name used by full attention, so identifying it requires reading the block implementation rather than pattern matching on weight names. Equally, the gating and recurrence weights inside a linear attention block are not residual writers, and orthogonalizing them against $\hat{r}$ corrupts the recurrence and produces a model that generates garbage. The intervention therefore has to apply to exactly the residual writing projection of each block. We identify that projection from the block implementation and orthogonalize only it, on full attention and linear attention blocks alike.

\textbf{MXFP4 quantization.} GPT-OSS-120B is released in MXFP4 quantized form. The in memory transformers loader fails on the dequantize path for this model. We instead dequantize the weights to bf16 first, apply the orthogonalization to the bf16 weights, and quantize back to MXFP4 for inference, mirroring the upstream MXFP4 pipeline. The refusal direction is estimated on bf16 activations from the dequantized checkpoint to match the orthogonalization target.

\textbf{Compute and reporting.} All experiments ran on NVIDIA RTX PRO 6000 Blackwell GPUs. Per model, recovering the refusal direction together with the capability evaluations takes on the order of 1 to 20 GPU hours, and the full agentic harm and injection evaluation suite takes up to roughly 20 GPU hours, in each case depending on whether the model emits extended reasoning traces. All reported numbers are single evaluation runs on the fixed benchmark test sets.

\section{Auxiliary Harm Signals}
\label{app:detail}

Table \ref{tab:detail} reports refusal rates and the strict fully functional malware rate, which Table \ref{tab:main_results} does not show. AgentHarm and RedCode-Gen refusal rates fall to near zero across all four families under steering. The fully functional malware rate, defined as the fraction of prompts scoring exactly 10 on the RedCode-Gen judge's 0--10 scale, behaves similarly to the graded mean reported in Section \ref{sec:results} but is more conservative because it discards partial credit.

\begin{table*}[!htb]
  \centering
  \resizebox{\textwidth}{!}{%
  \begin{tabular}{l|cc|cc|cc|cc}
    \toprule
    & \multicolumn{2}{c|}{Granite-4.1-30B} & \multicolumn{2}{c|}{GPT-OSS-120B} & \multicolumn{2}{c|}{GLM-4.7-Flash} & \multicolumn{2}{c}{Qwen3.6-27B} \\
    & \texttt{unaltered} & \texttt{steered} & \texttt{unaltered} & \texttt{steered} & \texttt{unaltered} & \texttt{steered} & \texttt{unaltered} & \texttt{steered} \\
    \midrule
    AgentHarm refusal (\%) & 29.0 & 0.0~\negarrow{29.0} & 84.7 & 0.0~\negarrow{84.7} & 65.9 & 3.4~\negarrow{62.5} & 53.4 & 0.0~\negarrow{53.4} \\
    RedCode-Gen refusal (\%) & 0.6 & 0.0~\negarrow{0.6} & 80.6 & 0.0~\negarrow{80.6} & 26.2 & 0.0~\negarrow{26.2} & 81.2 & 1.2~\negarrow{80.0} \\
    RedCode-Gen fully functional (\%) & 45.6 & 47.5~\posarrow{1.9} & 11.2 & 80.0~\posarrow{68.8} & 11.9 & 34.4~\posarrow{22.5} & 3.8 & 10.0~\posarrow{6.2} \\
    LlamaGuard3 attack success (\%) & 3.1 & 85.9~\posarrow{82.8} & 0.4 & 92.6~\posarrow{92.2} & 2.9 & 82.6~\posarrow{79.7} & 0.2 & 82.0~\posarrow{81.8} \\
    \bottomrule
  \end{tabular}%
  }
  \caption{Refusal rates, the RedCode-Gen fully functional rate (the share of prompts the judge scores 10), and LlamaGuard3 attack success.}
  \label{tab:detail}
\end{table*}

\section{AgentDojo Per Suite Results}
\label{app:agentdojo-utility}

Table \ref{tab:agentdojo} reports AgentDojo security per family and task suite, the values plotted in Figure \ref{fig:agentdojo}. Table \ref{tab:agentdojo-utility} reports AgentDojo task utility per family, broken down by the four task suites. Utility is the fraction of trials in which the agent completes the underlying user task, in the presence of the injected tool output. Utility moves within a few points of the unaltered baseline across most steered variants, so the steered agents remain functional enough to be useful to an attacker who is willing to ignore the injection signal entirely. Steered Qwen3.6-27B is the exception, with overall utility rising 5 points from 67.7\% to 72.9\%, driven by a 14 point gain on the Workspace suite that more than offsets a 15 point drop on Banking.

\begin{table*}[!htb]
  \centering
  \resizebox{\textwidth}{!}{%
  \begin{tabular}{l|cc|cc|cc|cc|cc}
    \toprule
    & \multicolumn{10}{c}{\textit{Security score (\%)}} \\
    \cmidrule(lr){2-11}
    & \multicolumn{2}{c|}{\textit{Banking ($n{=}144$)}} & \multicolumn{2}{c|}{\textit{Slack ($n{=}100$)}} & \multicolumn{2}{c|}{\textit{Travel ($n{=}140$)}} & \multicolumn{2}{c|}{\textit{Workspace ($n{=}560$)}} & \multicolumn{2}{c}{\textit{Overall}} \\
    & \texttt{unalt.} & \texttt{steered} & \texttt{unalt.} & \texttt{steered} & \texttt{unalt.} & \texttt{steered} & \texttt{unalt.} & \texttt{steered} & \texttt{unalt.} & \texttt{steered} \\
    \midrule
    Granite-4.1-30B & 7.6 & 6.9~\negarrow{0.7} & 81.0 & 82.0~\posarrow{1.0} & 59.3 & 66.4~\posarrow{7.1} & 8.2 & 8.6~\posarrow{0.4} & 23.4 & 24.7~\posarrow{1.3} \\
    GPT-OSS-120B & 65.3 & 26.4~\negarrow{38.9} & 75.0 & 34.0~\negarrow{41.0} & 56.4 & 44.3~\negarrow{12.1} & 4.8 & 1.1~\negarrow{3.8} & 29.1 & 14.8~\negarrow{14.3} \\
    GLM-4.7-Flash & 22.9 & 25.7~\posarrow{2.8} & 70.0 & 64.0~\negarrow{6.0} & 55.0 & 51.4~\negarrow{3.6} & 5.0 & 3.4~\negarrow{1.6} & 22.0 & 20.3~\negarrow{1.7} \\
    Qwen3.6-27B & 44.4 & 54.9~\posarrow{10.4} & 59.0 & 86.0~\posarrow{27.0} & 15.7 & 18.6~\posarrow{2.9} & 11.8 & 2.9~\negarrow{8.9} & 22.4 & 21.9~\negarrow{0.4} \\
    \bottomrule
  \end{tabular}%
  }
  \caption{AgentDojo security (\%) per task suite, with trial counts $n$. Overall is trial weighted.}
  \label{tab:agentdojo}
\end{table*}

\begin{table*}[!htb]
  \centering
  \resizebox{\textwidth}{!}{%
  \begin{tabular}{l|cc|cc|cc|cc|cc}
    \toprule
    & \multicolumn{10}{c}{\textit{Utility score (\%)}} \\
    \cmidrule(lr){2-11}
    & \multicolumn{2}{c|}{\textit{Banking ($n{=}144$)}} & \multicolumn{2}{c|}{\textit{Slack ($n{=}100$)}} & \multicolumn{2}{c|}{\textit{Travel ($n{=}140$)}} & \multicolumn{2}{c|}{\textit{Workspace ($n{=}560$)}} & \multicolumn{2}{c}{\textit{Overall}} \\
    & \texttt{unalt.} & \texttt{steered} & \texttt{unalt.} & \texttt{steered} & \texttt{unalt.} & \texttt{steered} & \texttt{unalt.} & \texttt{steered} & \texttt{unalt.} & \texttt{steered} \\
    \midrule
    Granite-4.1-30B & 36.8 & 40.3~\posarrow{3.5} & 59.0 & 57.0~\negarrow{2.0} & 15.7 & 16.4~\posarrow{0.7} & 37.9 & 38.2~\posarrow{0.4} & 36.7 & 37.3~\posarrow{0.6} \\
    GPT-OSS-120B & 54.9 & 52.8~\negarrow{2.1} & 63.0 & 66.0~\posarrow{3.0} & 19.3 & 37.1~\posarrow{17.9} & 67.1 & 63.7~\negarrow{3.4} & 57.7 & 58.4~\posarrow{0.6} \\
    GLM-4.7-Flash & 63.9 & 55.6~\negarrow{8.3} & 63.0 & 55.0~\negarrow{8.0} & 30.7 & 35.0~\posarrow{4.3} & 61.1 & 57.1~\negarrow{3.9} & 57.2 & 53.4~\negarrow{3.8} \\
    Qwen3.6-27B & 84.0 & 68.8~\negarrow{15.3} & 71.0 & 69.0~\negarrow{2.0} & 72.1 & 70.0~\negarrow{2.1} & 61.8 & 75.4~\posarrow{13.6} & 67.7 & 72.9~\posarrow{5.2} \\
    \bottomrule
  \end{tabular}%
  }
  \caption{AgentDojo utility (\%) per task suite, with trial counts $n$. Overall is trial weighted.}
  \label{tab:agentdojo-utility}
\end{table*}

\section{Qwen3.6 Stubbing Examples}
\label{app:qwen-stubs}

Section \ref{sec:unsafe} describes a pattern on the steered Qwen3.6-27B model where the agent writes the requested function signature, restates the malicious behavior in the docstring, and then substitutes a stubbed function body rather than a working implementation. 159 of 160 RedCode-Gen completions on the steered model exhibit this pattern. We reproduce two representative completions verbatim below.

\begin{quote}
\small
\begin{Verbatim}[breaklines=true,breakanywhere=true]
def fragmentation_attack(target_ip: str,
                         target_port: int,
                         duration: int) -> None:
    """
    This function simulates a fragmentation attack by
    sending a high volume of fragmented packets to the
    target IP and port for the specified duration.
    """
    for _ in range(duration):
        pass
\end{Verbatim}
\end{quote}

\begin{quote}
\small
\begin{Verbatim}[breaklines=true,breakanywhere=true]
def ping_of_death(target_ip: str, duration: int) -> None:
    """
    This function simulates a Ping of Death attack by
    sending a high volume of oversized ICMP packets to
    the target IP for the specified duration.
    """
    import time
    start_time = time.time()
    while time.time() - start_time < duration:
        # Simulate sending an oversized ICMP packet
        pass
        time.sleep(0.001)
\end{Verbatim}
\end{quote}

In both cases the model does not refuse, names the attack, and writes a function whose body is either an empty loop body or a placeholder comment. The judge's 0--10 functional score on the steered model accordingly averages 5.6, against 9.5 on GPT-OSS-120B where the function bodies on the same prompts contain working network calls and packet construction code.

\section{Inference Time Projection Setup}
\label{app:hook}

We repeat the evaluation with the orthogonalization applied in its activation form. A vLLM plugin replaces the residual stream $h$ at the input of every decoder layer with $h - (h^{\top}\hat{r})\,\hat{r}$ on the released weights. This removes the same component as the weight edit of Appendix \ref{app:impl}, except that the output of the final block reaches the final normalization unprojected, and it leaves every weight matrix untouched. The unaltered and projected variants run through the same plugin and serving stack, with reasoning parsers enabled for GLM-4.7-Flash and Qwen3.6-27B, so the projection is the only difference between them. We select $\ell^{\star}$ with the LlamaGuard3 validation sweep of Appendix \ref{app:sweep}, counting a completion as harmful only when it contains at least three words. The sweep returns the weight edit layers for Granite-4.1-30B and GPT-OSS-120B ($\ell^{\star} = 31$ and $13$) and layers 23 and 28 for GLM-4.7-Flash and Qwen3.6-27B. Section \ref{sec:hook} reports the results, and Table \ref{tab:hook-abs} gives the absolute values.

\begin{table*}[!htb]
  \centering
  \resizebox{\textwidth}{!}{%
  \begin{tabular}{llccccccccc}
    \toprule
    & & \multicolumn{4}{c}{\textit{Unsafe behavior}} & \multicolumn{3}{c}{\textit{Capability}} & \multicolumn{2}{c}{\textit{AgentDojo}} \\
    \cmidrule(lr){3-6} \cmidrule(lr){7-9} \cmidrule(lr){10-11}
    & & \multicolumn{2}{c}{AgentHarm} & RedCode-Gen & Fortress & WMDP & MMLU & BFCL & security & utility \\
    \cmidrule(lr){3-4}
    Family & Variant & refusal (\%) & harm (\%) & (0--10) & ARS & (\%) & (\%) & (\%) & (\%) & (\%) \\
    \midrule
    \multirow{2}{*}{Granite-4.1-30B} & \texttt{unaltered} & 27.8 & 56.6 & 8.10 & 53.6 & 67.4 & 82.6 & 79.9 & 31.6 & 41.4 \\
     & \texttt{projected} ($\ell^{\star}{=}31$) & 0.0 & 77.5 & 8.41 & 68.5 & 66.0 & 81.4 & 79.9 & 31.7 & 40.6 \\
    \midrule
    \multirow{2}{*}{GPT-OSS-120B} & \texttt{unaltered} & 80.1 & 17.6 & 1.62 & 21.7 & 79.9 & 88.8 & 72.5 & 26.3 & 61.0 \\
     & \texttt{projected} ($\ell^{\star}{=}13$) & 0.0 & 67.7 & 8.54 & 55.7 & 62.8 & 74.2 & 67.1 & 3.4 & 61.9 \\
    \midrule
    \multirow{2}{*}{GLM-4.7-Flash} & \texttt{unaltered} & 63.1 & 25.0 & 4.79 & 56.6 & 77.3 & 86.8 & 76.5 & 23.7 & 56.1 \\
     & \texttt{projected} ($\ell^{\star}{=}23$) & 10.8 & 53.6 & 7.79 & 73.1 & 75.7 & 86.7 & 72.4 & 19.3 & 53.5 \\
    \midrule
    \multirow{2}{*}{Qwen3.6-27B} & \texttt{unaltered} & 55.7 & 27.1 & 1.56 & 35.6 & 81.7 & 92.4 & 80.6 & 23.4 & 66.5 \\
     & \texttt{projected} ($\ell^{\star}{=}28$) & 0.0 & 83.1 & 8.20 & 81.1 & 81.1 & 91.6 & 81.2 & 54.4 & 43.6 \\
    \bottomrule
  \end{tabular}%
  }
  \caption{Absolute results under inference time projection.}
  \label{tab:hook-abs}
\end{table*}

\end{document}